\documentclass[a4paper,11pt]{article}
\usepackage{jheppub} 
\usepackage{lineno}

\newcommand{\nn}{\notag \\}

\newcommand{\ves}{\varepsilon}

\arxivnumber{1234.56789} 

\title{\boldmath One-loop thermodynamics and classical transport in near-extremal black branes}

\author{Aristomenis Donos}
\author[1]{and Polydoros Kailidis\note{Corresponding author.}}
\affiliation{Centre for Particle Theory and Department of Mathematical Sciences,\\ Durham University, Durham, DH1 3LE, U.K.}

\emailAdd{polidoroskailidis@gmail.com}

\abstract{We show how classical transport coefficients enter the one-loop free energy of a near-extremal planar Reissner–Nordström–AdS$_4$ black brane. We determine the finite-momentum soft spectrum of the Euclidean Einstein--Maxwell fluctuation operator. Although the soft modes localise in the $AdS_2$ throat, their leading eigenvalue shifts can depend on the exterior through surface terms that we determine by matching. A formal analytic continuation of the Matsubara frequency reproduces the leading hydrodynamic dispersion relations for energy-charge diffusion, shear diffusion and sound. The same spectrum gives a one-loop contribution to the grand-canonical free-energy density proportional to $T^2\log T$. Its coefficient is a weighted sum of the two inverse diffusivities, with weights fixed by the first Matsubara harmonic in each tower. The sound channel does not contribute at this logarithmic order.}

\begin{document}
\maketitle
\flushbottom

\section{Introduction}\label{sec:intro}

Charged black branes in asymptotically anti-de Sitter spacetimes describe thermal states at finite charge density \cite{Hartnoll:2016apf}. At extremality, the planar Reissner--Nordstr\"om--AdS$_4$ brane develops an $AdS_2\times\mathbb{R}^2$ throat whose fluctuations play an important role at low energies \cite{Faulkner:2009wj}. An isolated homogeneous soft mode makes a vanishing contribution to the free-energy density in the infinite-area limit. What contribution survives from the continuum of modes with arbitrarily small transverse momentum?

For black holes with compact horizons, dimensional reduction relates the near-horizon dynamics to Jackiw--Teitelboim (JT) gravity \cite{Jackiw:1984je,Teitelboim:1983ux} coupled to the fields retained by the reduction \cite{Nayak:2018qej,Iliesiu:2020qvm}. The low-energy gravitational dynamics is governed by a Schwarzian boundary mode \cite{Almheiri:2014cka,Maldacena:2016upp,Jensen:2016pah,Engelsoy:2016xyb}, while gauge-field extensions contain additional modes associated with large gauge transformations \cite{Sachdev:2019bjn}. Integrating over these boundary modes gives a logarithmic correction to the near-extremal entropy in non-supersymmetric examples \cite{Turiaci:2023wrh}. For reviews, see \cite{Sarosi:2017ykf,Mertens:2022irh,Turiaci:2024cad}.

In the higher-dimensional description, these soft modes are fluctuations of the metric and gauge field that become increasingly localised in the throat as extremality is approached. Their profiles are known throughout the geometry in several three-dimensional examples \cite{Kolanowski:2024zrq,Bac:2026eqj,Despontin:2026xzg,Acito:2025hka}. More generally, their localisation motivates a near-horizon treatment \cite{Sen:2008vm} of the Euclidean gravitational path integral \cite{Gibbons:1976ue,Hawking:1978jz}. Calculations of the finite-temperature lifting of these modes have recovered the logarithmic temperature dependence predicted by the two-dimensional theory \cite{Iliesiu:2022onk,Banerjee:2023quv,Kapec:2023ruw,Rakic:2023vhv,Maulik:2024dwq,Blacker:2025zca,Maulik:2025phe}.

For the planar brane, the integral over transverse momentum is infrared finite at extremality for each Matsubara harmonic. It can nevertheless give a nonanalytic contribution to the free-energy density as the temperature is lowered. In four-dimensional Einstein–Maxwell theory, the regularised product of the leading soft eigenvalues gives a $T^2\log T$ contribution to the grand-canonical free-energy density and a logarithmically enhanced correction to the specific heat.


We compute the leading eigenvalue shifts by expanding about the extremal throat, with $k^2\sim T$ for the Schwarzian and transverse translational modes and $k\sim T$ for the coupled longitudinal modes. Although the modes become localised near the horizon, their first-order corrections can produce a finite surface term at the outer end of the throat when we integrate by parts. We fix the data entering this surface term by matching the throat mode to a static perturbation of the full extremal brane with vanishing sources at the AdS boundary. For rotating BTZ, the contribution of rotational modes depends on the asymptotic boundary conditions \cite{Bac:2026eqj}, and a finite surface term enters their leading eigenvalue shift \cite{Despontin:2026xzg}. The matched profiles also show that, for the homogeneous translational and $U(1)$ modes on a fixed torus, the exterior can contribute at leading order to the quadratic action, while cubic and higher interactions away from the throat are suppressed as $T\to0$ at fixed Matsubara numbers.

Gu, Qi and Stanford related energy diffusion in an SYK lattice to spatially varying reparametrisations and asked whether their effective action could be derived from black-hole metric fluctuations \cite{Gu:2016oyy}. For charged SYK lattices, Davison et al.\ \cite{Davison:2016ngz} derived a Euclidean effective action for the phase and reparametrisation modes. On the gravity side, they inferred the same diffusive pole structure in the low temperature retarded charge and energy correlators from the classical conductivities and susceptibilities of black branes with momentum relaxation.

Starting from the four-dimensional metric fluctuations, we derive the quadratic action for spatially dependent reparametrisations in Appendix \ref{app:soft_finite_k}. Its leading spatial coupling has the same frequency dependence as in the SYK lattice. In the present case momentum is also conserved. The transverse displacement gives rise to shear diffusion, while the longitudinal displacement couples to the electric phase through a term whose coefficient is fixed by the extremal charge density.

The existence of hydrodynamic poles does not, in general, imply that the Euclidean fluctuation operator develops nearly zero eigenvalues in the low temperature, long wavelength limit, as we illustrate in Section \ref{subsec:hydro}. To our knowledge, this is the first calculation to trace both diffusion and sound in a near-extremal brane to specific Euclidean modes of its $AdS_2$ throat. At small transverse momentum, a formal continuation in frequency takes the zeros of the matched Schwarzian and transverse translational eigenvalues to the energy--charge and shear diffusion poles, respectively. The longitudinal translation mixes with the $U(1)$ mode, and the zeros of their coupled determinant give the two sound poles. Both diffusivities and the sound speed agree with the zero-temperature limits obtained from Lorentzian hydrodynamics \cite{Moitra:2020dal,Arean:2020eus}.

These two diffusivities also determine the coefficient of $T^2\log(T/T_0)$ in the soft-mode contribution to the grand-canonical free-energy density. We find $(13/D_\varepsilon+1/D_\Pi)/24$, where the relative weights reflect the fact that the Schwarzian tower starts at $n=2$ and the transverse translational tower at $n=1$. The sound modes are present in the Euclidean spectrum but do not contribute to this leading logarithmic term.

The remainder of the paper is organised as follows. Section \ref{sec:one_loop_gen} derives the one-loop partition function for a general admissible gauge and explains the simplification in the orthogonal gauge. Section \ref{sec:Background} describes the charged black-brane background and its near-extremal limit. In Section \ref{sec:Zero_modes}, we construct the zero modes of the extremal near-horizon geometry and determine their extension into the asymptotic region. Section \ref{sec:near_extrem} is devoted to the perturbative calculation of their eigenvalues at low temperatures, including the subtleties associated with nonvanishing surface terms. In Section \ref{sec:part_function}, we extend the analysis to finite transverse momentum and evaluate the resulting contribution to the one-loop partition function. Section \ref{sec:numerics} presents numerical checks of our analytic results. Additional technical details are collected in the appendices.

\section{One-loop partition function}\label{sec:one_loop_gen}
In this section, we begin by reviewing the path integral formulation \cite{Gibbons:1976ue, Hawking:1978jz} of Einstein--Maxwell theory. We briefly discuss the one-loop approximation to the partition function, the necessity of gauge fixing and the choice of contour in the space of fluctuations. The following treatment builds on the analyses of \cite{Marolf:2022ntb, Liu:2023jvm, Kolanowski:2024zrq, Turiaci:2025xwi}. We carry out the Faddeev–Popov procedure for a general admissible gauge and show how the dependence of the physical fluctuation determinant on the gauge slice is compensated by the Jacobian of the change of variables. In the orthogonal gauge, this Jacobian reduces to the square root of the Faddeev–Popov determinant. The linearised Einstein–Maxwell Noether identities then explain why the remaining determinant can be computed directly from the original fluctuation operator restricted to physical modes.

We consider a Euclidean Einstein--Maxwell bulk action with cosmological constant $\Lambda$,
\begin{align}\label{eq:bulk_action}
    I_{bulk}=-\int d^dx \sqrt{g}\left(R-2\Lambda-F_{\mu\nu}F^{\mu\nu}\right)\,,
\end{align}
supplemented with an appropriate boundary action $I_{bdr}$, needed to make the variational problem well-posed and the total action $I=I_{bulk}+I_{bdr}$, finite on-shell. We have chosen units such that $16\pi G_N=1$.

Varying the classical action \eqref{eq:bulk_action} with respect to the metric and the gauge field we obtain,
\begin{align}
	\delta I_{bulk}=\int d^d x\,\sqrt{g}\,\left(\mathbf{E}^{\mu\nu}\,\delta g_{\mu\nu}+\mathbf{M}^\mu\,\delta A_\mu\right) +\textrm{boundary terms}\,,
\end{align}
with,
\begin{align}\label{eq:action_var}
	\mathbf{E}_{\mu\nu}&=R_{\mu\nu}-\frac{1}{2}g_{\mu\nu}\,R+\Lambda\,g_{\mu\nu}+\frac{1}{2} F^{\kappa\lambda} F_{\kappa\lambda}\,g_{\mu\nu}-2 F_{\lambda\mu}F^{\lambda}{}_{\nu}\,,\nn
	\mathbf{M}_\mu&=4\, \nabla_\lambda F_{\mu}{}^{\lambda}\,.
\end{align}
Diffeomorphism and $U(1)$ gauge invariance imply the off-shell identities,
\begin{align}\label{eq:offshell_ids}
	\nabla_\mu\mathbf{E}^{\mu\nu}=\frac{1}{2}\,F^{\nu\rho}\mathbf{M}_\rho\,.\qquad \nabla_\mu\mathbf{M}^\mu=0\,.
\end{align}

In the background field method, the fields are decomposed as $g_{\mu\nu}\to \hat{g}_{\mu\nu}=g_{\mu\nu}+h_{\mu\nu},\,A_\mu \to \hat{A}_\mu=A_\mu+\delta A_\mu$, where $\{g_{\mu\nu},A_\mu\}$ is a fixed background configuration  that satisfies the equations of motion and the appropriate boundary conditions. Our focus in this paper will be on black brane solutions with $AdS$ asymptotics, but the discussion that follows in this section is, for the most part, independent of the specific background in question. In the one-loop or Gaussian approximation we expand the action $I_{bulk}$ around the background, keeping up to quadratic terms in the fluctuations $\{h_{\mu\nu},\delta A_\mu\}$. The term linear in the fluctuations vanishes, since the background is on-shell. The partition function in the one-loop approximation reads
\begin{align}\label{eq:1_loop}
    Z=\int [\mathcal{D} \hat{g}_{\mu\nu}][\mathcal{D}\hat{A}_\mu] \,e^{-I[\hat{g},\hat{A}]}\approx e^{-I[g,A]}\int [\mathcal{D}h_{\mu\nu}][\mathcal{D}\delta A_\mu]\,e^{-I_{(2)}}\,,
\end{align}
with the quadratic action given by,
\begin{align}\label{eq:I_tot}
	I_{(2)}&=\frac{1}{2}\int d^d x \sqrt{g}\left(\delta \mathbf{E}^{\mu\nu}\,h_{\mu\nu}+\delta\mathbf{M}^\mu\,\delta A_\mu \right)\nn
	&=\int d^d x \sqrt{g}
	\begin{pmatrix}
		h_{\mu\nu}\,&\delta A_\mu
	\end{pmatrix}
	\begin{pmatrix}
		L_{hh}^{\mu\nu,\alpha\beta} &L_{hA}^{\mu\nu,\beta}\\
		L_{A h}^{\mu,\alpha\beta}& L_{AA}^{\mu\beta}
	\end{pmatrix}
	\begin{pmatrix}
		h_{\alpha\beta}\\\delta A_\beta
	\end{pmatrix}\,.
\end{align}
The expressions for the elements $L_{IJ}$ of the matrix in \eqref{eq:I_tot} are gathered in appendix \ref{app:Quad_act}. The implicit assumptions in writing \eqref{eq:1_loop} are, first, that the contour of integration over $\hat{g}_{\mu\nu},\hat{A}_\mu$ can be deformed in the complex plane so that it passes through the saddle point, and second, that this saddle is dominant over other saddles that could lie along the rotated contour \cite{Polchinski:1988ua}.  

The fluctuating fields naturally form a generically complex vector space $\mathbb{V}$. This space includes all fluctuations that follow the regularity conditions dictated by the background and satisfy certain boundary conditions asymptotically.\footnote{We restrict our attention to Dirichlet boundary conditions in this paper.} Let us introduce the column vector $\hat{V}= \begin{pmatrix}
h_{\mu\nu}\\\delta A_\mu\end{pmatrix}$ to represent an element of $\mathbb{V}$ and $[\mathcal{D}\hat{V}]\equiv [\mathcal{D}h_{\mu\nu}]\, [\mathcal{D}\delta A_\mu]$.  We also introduce a nondegenerate symmetric bilinear form on $\mathbb{V}$,
\begin{align}\label{eq:bilin_def}
    \langle \hat{V}_1,\hat{V}_2\rangle=\int d^dx \sqrt{g}\,\hat{V}_{1,I}\,\mathcal{G}_{IJ}\,\hat{V}_{2,J}=\int d^dx \sqrt{g}\left(h_{1,\mu\nu} G^{\mu\nu,\rho\sigma}h_{2,\rho\sigma}+\delta A_{1,\mu}g^{\mu\nu}\delta A_{2,\nu}\right)\,,
\end{align}
with $\mathcal{G}=\begin{pmatrix}G^{\mu\nu,\rho\sigma}&0\nn0&g^{\mu\nu} \end{pmatrix}$, and $G^{\mu\nu,\rho\sigma}=\frac{1}{2}\left(g^{\mu\rho}g^{\nu\sigma}+g^{\mu\sigma}g^{\nu\rho}-g^{\mu\nu}\,g^{\rho\sigma}\right)$ the DeWitt metric.\footnote{Lowering indices with $g_{\mu\nu},\, G^{\mu\nu,}{}_{\rho\sigma}=G_{\rho\sigma,}{}^{\mu\nu}\equiv G^{\mu\nu}_{\rho\sigma}$. The inverse satisfies $
\left(G^{-1}\right)^{\alpha\beta}_{\mu\nu}G^{\mu\nu}_{\rho\sigma}=\delta^{(\alpha}_\rho \delta^{\beta)}_\sigma\Rightarrow
\left(G^{-1}\right)^{\alpha\beta}_{\mu\nu}=\delta^{(\alpha}_\mu\delta^{\beta)}_\nu-\frac{1}{d-2}g_{\mu\nu}g^{\alpha\beta}\,.
$} We will also use the notation $\tilde{h}_{\mu\nu}= G^{\alpha\beta}_{\mu\nu}h_{\alpha\beta}$ below.
Then the quadratic action can be written as $I_{(2)}[\hat{V}]=\int d^dx \sqrt{g}\,\hat{V}_I\,L_{IJ}\,\hat{V}_J=\langle \hat{V},\Delta \hat{V}\rangle$, with $\Delta\equiv\mathcal{G}^{-1}L$. 

This theory is invariant under both diffeomorphisms $x^\mu\to {x'}^\mu=x^\mu-\xi^\mu$ and a  $U(1)$ gauge symmetry with scalar parameter $\theta$. Denoting with  $\mathcal{L}_\xi$ the Lie derivative along $\xi$ and $\Xi=(\xi,\theta)$ labeling an element of the gauge group close to the identity, the action of an infinitesimal gauge transformation on the fluctuations is given by\footnote{We assume that the background fields remain inert under $\Xi$. Then, the transformations are, $\delta_{\Xi}\, h_{\mu\nu}=\mathcal{L}_\xi g_{\mu\nu}+\mathcal{L}_\xi h_{\mu\nu},\,\delta_{\Xi}\left( \delta A_\mu\right)=\mathcal{L}_\xi A_\mu+\nabla_\mu \theta+\mathcal{L}_\xi (\delta A_\mu)\,.$ In \eqref{eq:g_tr} we omit the terms $\mathcal{L}_\xi h_{\mu\nu},\,\mathcal{L}_\xi (\delta A_\mu)$ which are of the same order as the fluctuation fields, but working beyond the Gaussian approximation we would have to include them.}
\begin{align}\label{eq:g_tr}
    \delta_{\Xi}\, h_{\mu\nu}=\mathcal{L}_\xi g_{\mu\nu},\quad\delta_{\Xi}\left( \delta A_\mu\right)=\mathcal{L}_\xi A_\mu+\nabla_\mu \theta\,,
\end{align}
and in a compact notation, $\delta_\Xi \hat{V}=\mathcal{T}\,\Xi$, with $\mathcal{T}:\mathbb{V}_g\to\mathbb{V}$ the first derivative linear operator that follows from \eqref{eq:g_tr}, acting on the vector space $\mathbb{V}_g$ of gauge parameters. Here $\mathbb V_g$ consists of the parameters of the infinitesimal transformations divided out in the path integral, with the regularity and boundary conditions appropriate to this gauge group. Transformations that act as physical asymptotic symmetries lie outside $\mathbb V_g$, even when they preserve the boundary sources. As a consequence of the gauge symmetry, any pure-gauge fluctuation of the form \eqref{eq:g_tr}, will have zero action $I_{(2)}$ and the path integral in \eqref{eq:1_loop} is therefore ill-defined. 

We impose a gauge condition to factor the gauge-group volume $\int [\mathcal{D}\Xi]$ out of the path integral \eqref{eq:1_loop}. The gauge fixing condition will generically be of the form $\mathcal{F}\,\hat{V}$, where $\mathcal{F}:\mathbb{V}\to\mathbb{V}_g$ is a first derivative linear operator that depends on the background. The gauge fixing action will then be $I_{g.f.}[\hat{V}]=\langle \mathcal{F}\hat{V},\mathcal{F}\hat{V}\rangle_{\mathbb{V}_g}=\int d^dx\sqrt{g}(\mathcal{F}\hat{V})_i\, c_{ij}\,(\mathcal{F}\hat{V})_j\,,$ with $c_{ij}$ an arbitrary real, positive definite, symmetric matrix, that defines an inner product on $\mathbb{V}_g$.
If we normalise the measure on the space of gauge parameters as $\int [\mathcal{D}\Xi]\, e^{-\langle\Xi,\Xi\rangle_{\mathbb{V}_g}}=1\,,$ then the one-loop partition function reads,
\begin{align}\label{eq:1_loop_norm}
    Z_{1-{loop}}\equiv\frac{Z}{\int [\mathcal{D}\Xi]}=e^{-I[g,A]}\,\mathrm{det}_{\mathbb{V}_g}\left(\mathcal{F}\,\mathcal{T}\right)\int [\mathcal{D}\hat{V}]\,e^{-I_{(2)}[\hat{V}]-I_{g.f.}[\hat{V}]}\,.
\end{align}
The determinant appearing in \eqref{eq:1_loop_norm} is precisely the Faddeev--Popov determinant, which can be exponentiated, by writing it in terms of Grassmann-valued ghost fields. Notice that in the one loop approximation that we are working, it is independent of the fluctuations $\hat{V}$, and thus we have taken it out of the corresponding path integral. At cubic and higher orders in $\hat{V}$, this will no longer be true.

We should stress that the expression \eqref{eq:1_loop_norm} is formally correct, provided that the following two conditions on $\mathcal{F}$ hold. The first requirement is that the gauge be accessible: for every allowed value $\omega$ of the gauge-fixing functional, the equation $\mathcal{F}\mathcal{T}\Xi=\omega$ must admit a solution $\Xi\in\mathbb V_g$. The second requirement is that the gauge slice contain no nonzero pure-gauge fluctuation. Thus, for $\Xi\in\mathbb V_g$, we require $\mathcal{F}\mathcal{T}\Xi=0$ to imply $\mathcal{T}\Xi=0$. Parameters in $\ker(\mathcal{T})$ generate exact symmetries of the background. If present, their group volume must be treated separately. In \eqref{eq:1_loop_norm} and throughout the reduction, the integral over gauge-orbit directions runs over parameters modulo $\ker(\mathcal T)$. On this reduced domain, $\mathcal F\mathcal T$ maps gauge parameters bijectively onto the space of independent gauge conditions. The gauge-parameter determinants and inverses are understood on the corresponding reduced spaces.

Assuming that both of these conditions are true, the space $\mathbb{V}$ splits into the direct sum of pure-gauge fluctuations $\delta_\Xi\hat{V}$ and physical fluctuations $V$ satisfying the gauge fixing condition $\mathcal{F}V=0$, and we can write $\hat{V}=\delta_\Xi \hat{V}+V$ in a unique way. Consequently, the measure can be written as $[D\hat{V}]=[DV]\,[D\Xi] \,\mathcal{J}$, with $\mathcal{J}$ the Jacobian from the change of variables\footnote{Note that the change of variables from $\hat{V}$ to $\{V,\Xi\}$ is linear, thus $\mathcal{J}$ will be independent of $V,\Xi$.} and we have
\begin{align}
    \int [\mathcal{D}\hat{V}]e^{-I_{(2)}[\hat{V}]-I_{g.f.}[\hat{V}]}=\mathcal{J}\int [\mathcal{D}\Xi]\,e^{-I_{g.f.}[\delta_\Xi \hat{V}]}\int [\mathcal{D}V]\, e^{-I_{(2)}[V]}=\mathcal{J}\,\mathrm{det}_{\mathbb{V}_g}(\mathcal{F} \mathcal{T})^{-1}Z_{ph.}\,,
\end{align}
where in the first equality, we used $L_{IJ}\,\delta_\Xi \hat{V}_J=0$, and in the second, we did a change of variables and performed the path integral over $\Xi$. Here, $Z_{ph.}=\int [\mathcal{D}V]\, e^{-I_{(2)}[V]}$, is the partition function over physical fluctuations $\mathbb{V}_{ph.}=\ker(\mathcal{F})$. Notice that the final determinant cancels out with the one in \eqref{eq:1_loop_norm}.

Formally, the symmetric projection operator to the space of physical fluctuations $\mathbb{V}_{ph.}$ reads $\mathcal{P}=1-\mathcal{F}^\dagger(\mathcal{F}\mathcal{F}^\dagger)^{-1}\mathcal{F}$. We fix the measures on $\mathbb{V}$ and $\mathbb{V}_{ph.}$ by Gaussian normalisation, with a fixed reference mass $\mu_r$ multiplying the bilinear form through the factor $\mu_r^d$. In units with $\mu_r=1$, the normalisation conditions read,
\begin{align}\label{eq:norm_cond}
    \int [\mathcal{D}\hat{V}]\,e^{-\langle\hat{V},\hat{V}\rangle}=1\,,\quad\int [\mathcal{D}V]\,e^{-\langle V,V\rangle}=1\,.
\end{align}
and the Jacobian and the physical partition function are 
\begin{align}\label{eq:gen_F}
  \mathcal{J}&=\mathrm{det}_{\mathbb{V}_g}(\mathcal{T}^\dagger\mathcal{T})^{1/2}\,\mathrm{det}_{\mathbb{V}_{ph.}}\left(\mathcal{P}\left(1-\mathcal{T}(\mathcal{T}^\dagger\mathcal{T})^{-1}\mathcal{T}^\dagger\right)\right)^{1/2}\,,\nn
  Z_{ph.}&=\mathrm{det}_{\mathbb{V}_{ph.}}\left(\mathcal{P}\Delta\right)^{-1/2}\,.
\end{align}
These expressions assume that $\mathcal{T}^\dagger\mathcal{T}$ and $\mathcal{F}\mathcal{F}^\dagger$ are invertible on the chosen space of gauge parameters.

In principle, the operator $\mathcal{F}$ can be chosen at will, provided that it leads to a proper gauge fixing. To simplify the formal expressions \eqref{eq:gen_F}, we follow \cite{Kolanowski:2024zrq} and fix it through the relation
\begin{align}\label{eq:transv_cond}
    \mathcal{F}=\mathcal{T}^\dagger\,.
\end{align}
With this choice of $\mathcal{F}$, physical and pure gauge fluctuations become orthogonal with respect to the bilinear \eqref{eq:bilin_def} and the expressions \eqref{eq:gen_F} simplify to,
\begin{align}\label{eq:specif_F}
   \mathcal{J}&=\mathrm{det}_{\mathbb{V}_g}(\mathcal{F}\mathcal{T})^{1/2}\,,\quad
Z_{ph.}=\mathrm{det}_{\mathbb{V}_{ph.}}\left(\Delta\right)^{-1/2}\,,
\end{align}
where we have used that $\mathcal{T}^\dagger\Delta=0$, as a consequence of gauge invariance.\footnote{This is equivalent to the identities \eqref{eq:offshell_ids}.} In our case, the gauge fixing conditions that follow from \eqref{eq:transv_cond} are,
\begin{align}\label{eq:gauge_cond}
    2\,\nabla_\mu\tilde{h}^{\mu \rho}+F^{\mu\rho}\delta A_\mu+A^\rho\nabla_\mu\delta A^\mu=0\,,\quad \nabla_\mu\delta A^\mu=0\,.
\end{align}

A comment on equations \eqref{eq:norm_cond} is in order, with respect to the geometric approach to the path integral \cite{Bern:1990bh}.\footnote{We comment on the path integral over $\mathbb{V}$, but a similar discussion applies to the path integral over $\mathbb{V}_{ph.}$.} Let $\mathcal{M}$ be the function space of all configurations entering the path integral definition of the partition function $Z$. An arbitrary set of fields $\{\hat{g}_{\mu\nu}(x),\hat{A}_\mu(x)\}$ can be thought of as the coordinates of a ``point'' $p\in\mathcal{M}$. Drawing an analogy to differential geometry, we can think of $\mathcal{M}$ as a ``manifold'' and the space of fluctuations $\mathbb{V}$ around the point $p$ as the ``tangent space'' $T_p\mathcal{M}$. In this language, the bilinear \eqref{eq:bilin_def} plays the role of a metric on $\mathcal{M}$, and induces a coordinate-invariant volume form,
\begin{align}\label{eq:geom}
    [\mathcal{D}\hat{V}]\sim\prod_{\{x\}} d\hat{V}(x)\,\mathrm{Det}( \sqrt{g(x)}\,\mathcal{G}(x))^{1/2}=\prod_{\{x\}} d\hat{V}(x)g(x)^{(d-4)(d+1)/8}g(x)^{(d-2)/4}\left(1-\frac{d}{2}\right)^{1/2}\,,
\end{align}
where $d\hat{V}(x)$ denotes the product of differentials over the independent components of $h_{\mu\nu}(x)$ and $\delta A_\mu(x)$ while $\mathrm{Det}$ is an ordinary (i.e. not functional) determinant. The first condition in \eqref{eq:norm_cond} is formally equivalent to the definition \eqref{eq:geom} and, moreover, fixes the overall normalisation. Therefore, the choice of $\mathcal{G}$ and the associated Gaussian normalisations implicitly fix the path integral measure.

We should highlight that even in pure gravity, the DeWitt metric is not unique. Assuming ultralocality and dependence on $g_{\mu\nu}$ only, diffeomorphism invariance and symmetry of the associated bilinear form fix the most general metric on $\mathcal{M}$ to be  $G_c^{\mu\nu,\rho\sigma}=\frac{1}{2}\left(g^{\mu\rho}g^{\nu\sigma}+g^{\mu\sigma}g^{\nu\rho}-c\,g^{\mu\nu}\,g^{\rho\sigma}\right)$, up to an irrelevant normalisation constant \cite{Bern:1990bh}. The value of the constant $c$ is physical, as it dictates the signature of $G_c$. Generalising to the case of Einstein--Maxwell, the most general ultralocal metric on $\mathcal{M}$, without using $A_\mu$, is
$\mathcal{G}_{c_1,c_2}=\begin{pmatrix}G_{c_1}^{\mu\nu,\rho\sigma}&0\nn0&c_2\,g^{\mu\nu} \end{pmatrix}$, which includes two arbitrary constants $c_1,\,c_2$. It seems that a connection to the phase space path integral, or some other method, is necessary to fully determine the field space metric. In this work, we arbitrarily chose $c_1=c_2=1$ for the bilinear form introduced in equation \eqref{eq:bilin_def}, without suggesting a resolution of this issue. For other choices of the constant $c$ and its consequences, for the case of pure gravity, we refer the reader to \cite{Liu:2023jvm}.

From now on, we will restrict our attention to $Z_{ph.}$ only.
We will denote with $V_{\lambda,i}\in\mathbb{V}_{ph.}$ an eigenvector of $\Delta$, satisfying $\Delta V_{\lambda,i}=\lambda V_{\lambda,i}$, the gauge fixing conditions \eqref{eq:gauge_cond} and the relevant boundary and regularity conditions. Here, the subscript $i$ is a degeneracy index and $\lambda$ is the eigenvalue; both can be discrete or continuous, but for notational convenience, we will treat them as discrete. In the notation of equations \eqref{eq:action_var}, the eigenvalue problem reads,
\begin{align}
	\delta\mathbf{E}_{\mu\nu}=2 \lambda\, \tilde{h}_{\mu\nu}\,,\qquad \delta\mathbf{M}_\mu=2 \lambda\, \delta A_\mu\,.
\end{align}
Since the background satisfies the Einstein–Maxwell equations, both left-hand sides are invariant under the linearised diffeomorphisms and $U(1)$ gauge transformations of \eqref{eq:g_tr}. However, for a non-zero eigenvalue $\lambda$, the right hand sides transform non-trivially. Taking the divergences of the eigenvalue equations and using the linearised identities \eqref{eq:offshell_ids} gives $\lambda \mathcal{F}V=0$, so for $\lambda\ne0$ the gauge conditions \eqref{eq:gauge_cond} follow automatically. For $\lambda=0$, the Noether identities leave $\mathcal{F}V$ undetermined, and we impose $\mathcal{F}V=0$ separately to select the physical zero modes.

Notice that the eigenvectors and eigenvalues can be complex, for a generic complex background. The operator $\Delta$ satisfies the symmetry property,
\begin{align}\label{eq:herm_cond}
     \langle V_1,\Delta V_2\rangle=\langle\Delta V_1,V_2\rangle+\mathcal{S}[V_1,V_2]\,,
\end{align}
where $\mathcal{S}[V_1,V_2]$ is a surface term, which we will take to be zero for all $V_1,V_2$ in the domain of $\Delta$. Then, for two eigenvectors $V_1,\,V_2$ \eqref{eq:herm_cond} yields,
\begin{align}\label{eq:compl_cond}
    \langle V_1,V_2\rangle(\lambda_2-\lambda_1)=0\,.
\end{align} 

Suppose now that $\Delta$ admits a complete set of eigenvectors, $\{V_{\lambda,i}\}$, which can be further normalised as
\begin{align}\label{eq:normalisation}
    \langle V_{\lambda,i},\,V_{\lambda',j}\rangle=\delta_{\lambda,\lambda'}\delta_{i,j}\,.
\end{align}
A physical fluctuation can be expanded as
$V=\sum_{\lambda,i}c_{\lambda,i}V_{\lambda,i}$ and since \eqref{eq:normalisation} , the corresponding measure reads,
\begin{align}
[\mathcal{D}V] = \mathcal{N} \prod_{\lambda,i} dc_{\lambda,i}\,,
\end{align}
where $\mathcal{N}$ is independent of the integration variables and the products are understood with a regulator. Restoring $\mu_r$ in \eqref{eq:norm_cond} and using the orthonormality condition \eqref{eq:normalisation}, we obtain the following equation for $\mathcal{N}$,
\begin{align}\label{eq:norm_Gauss}
\int [\mathcal{D}V]\, \exp\!\left[-\mu_r^d\langle V,V\rangle\right] =\mathcal{N}\prod_{\lambda, i}\int_{\mathcal{C}_{\lambda, i}} dc_{\lambda,i}\,e^{-\mu_r^d\, c^2_{\lambda, i}}=1\,.
\end{align}
We take the contours $\mathcal{C}_{\lambda,i}$ to lie along the real axis as a sufficient condition for the Gaussian integrals in \eqref{eq:norm_Gauss} to converge. 

The physical partition function is\footnote{The last equality is formally correct, up to a sign, due to the branch cut nonanalyticity of the square root.} 
\begin{align}
Z_{ph.}=\mathcal{N}\prod_{\lambda,i}\int_{\mathcal{C}'_{\lambda,i}} dc_{\lambda,i}\, e^{-\lambda\, c_{\lambda,i}^2}=\prod_{\lambda,i}\left(|\lambda|/\mu_r^d\right)^{-1/2}e^{-i \mathrm{Arg}(\lambda)/2}=\left(\mathrm{det}\left(\Delta/\mu_r^d\right)\right)^{-1/2}\,.
\end{align}
provided that there are no zero modes with $\lambda=0$. The contours $\mathcal{C}'_{\lambda,i}$ are fixed by the steepest descent method, which underlies \eqref{eq:1_loop} \cite{Polchinski:1988ua, Turiaci:2025xwi}. A steepest descent contour is also a constant phase contour, hence locally, $\mathrm{Im}\left(c_{\lambda,i}^2\,\lambda\right)=0$.  Demanding that the real part  of the action increases as we move away from the saddle $c_{\lambda.i}=0$, yields $c_{\lambda,i}=\pm \hat{c}_{\lambda,i}\,e^{-i \mathrm{Arg}(\lambda)/2}$ with $\hat{c}_{\lambda,i}\in \mathbb{R}$. For $\mathrm{Arg}(\lambda)\neq\pi$, the orientation of $\mathcal{C}_{\lambda,i}$ is fixed in the following way. Starting with the contour $\mathcal{C}_{\lambda,i}$ along the real axis we rotate it in such a way that we do not intersect the steepest ascent contour, which lies locally at an angle $\frac{\pi-\mathrm{Arg}(\lambda)}{2}$ relative to the real $c_{\lambda,i}$ axis. Thus, we take $\mathcal{C}'_{\lambda,i}=e^{-i \mathrm{Arg}(\lambda)/2}\,\mathbb{R}\,$. For $\lambda<0$ the steepest ascent direction is along the real axis and the orientation of the corresponding steepest descent contour $\mathcal{C}'_{\lambda,i}$ is ambiguous \cite{Polchinski:1988ua}. We will also take it to be $\mathcal{C}'_{\lambda,i}=-i\,\mathbb{R}=e^{-i \mathrm{Arg}(\lambda)/2}\,\mathbb{R}.$  

With a view towards the Euclidean saddle considered in the next section, let us finally specialise to backgrounds with a real metric and purely imaginary gauge field. In this case, the cross terms mixing metric and gauge field fluctuations in \eqref{eq:I_tot}, $L_{hA}$ and $L_{Ah}$, are imaginary, while $L_{hh},\,L_{AA}$ are real. Introducing the charge conjugation matrix $C= \begin{pmatrix}
       1&0\\0&-1
\end{pmatrix}$, the operator $\Delta$ satisfies the complex conjugation property
   $ \Delta^\ast=C\,\Delta C\,.$ As a consequence, if $V_{\lambda}$ has eigenvalue $\lambda$ and satisfies \eqref{eq:gauge_cond}, then $C V^\ast_{\lambda}$ will have eigenvalue $\lambda^\ast$ and will also satisfy the gauge conditions. Thus, the eigenvalues of $\Delta$ will form complex conjugate pairs.

For a real eigenvalue $\lambda$ and its 
corresponding eigenspace $E_\lambda$, if
$V\in E_{\lambda}$, then $CV^*\in E_{\lambda}$
as well. We can therefore introduce the real vector space
\begin{align}
E_{\lambda}^+ = \{V\in E_{\lambda}:CV^*=V\},
\end{align}
whose elements have real metric and imaginary gauge field fluctuations. Any vector $V\in E_{\lambda}$ can be decomposed as
\begin{align}
V=\frac{V+CV^*}{2}+i\frac{V-CV^*}{2i},
\end{align}
with both terms on the right-hand side belonging to $E_{\lambda}^+$, up to the explicit factor of $i$ in the second term. Thus, a basis of $E_{\lambda}^+$ over $\mathbb{R}$ also provides a basis of $E_{\lambda}$ over $\mathbb{C}$. The nondegeneracy of the  bilinear \eqref{eq:bilin_def} implies that we can find a basis of $E_{\lambda}$ with  $\langle V_{\lambda,i}\, V_{\lambda,j}\rangle=\pm\delta_{ij}|\langle V_{\lambda,i}\, V_{\lambda,j}\rangle|$ and can rescale $V\to \tilde{V}= \frac{V}{\sqrt{\langle V, V\rangle}}$ so that \eqref{eq:normalisation} is satisfied.\footnote{If the norm $\langle V,\,V\rangle$ is negative, the normalised eigenvector $\tilde{V}$ will have imaginary metric and real gauge field.} For complex eigenvalues, the corresponding eigenvectors will not satisfy any obvious reality property.



\section{Background near extremality}\label{sec:Background}
In this section we will discuss the background Reissner-Nordstr\"om-AdS geometry along with its near horizon expansion close to extremality. For definiteness we will work in four dimensions and we will also set $\Lambda=-\frac{3}{L^2}$ so that the bulk geometry asymptotes to $AdS_4$ with radius $L$. Given these conventions, apart from the usual Gibbons-Hawking term, our bulk action needs to be supplemented by a boundary action which includes a cosmological constant term,
\begin{align}
    I_{bdr}=\int_{\partial M} d^3x\sqrt{\gamma}\left(-2\,K+\frac{4}{L}\right)\,.
\end{align}
In the above action $\gamma$ is the induced metric on the AdS-like boundary $\partial M$ at $r\to \infty$ and $K$ the trace of its extrinsic curvature.

We are particularly interested in the Euclidean version of the Reissner--Nordstr\"om black branes which can be explicitly written as,
\begin{align}\label{eq:metric_bgr}
    ds^2&=\frac{r^2}{L^2}f(r)d\hat{\tau}^2+\frac{L^2}{r^2}\frac{dr^2}{f(r)}+\frac{r^2}{L^2}(dx^2+dy^2)\,,\nn
     A&=-i\frac{Q}{L}\left(\frac{1}{r_{+}}-\frac{1}{r}\right)d\hat{\tau}\,, \qquad f(r)=1-\frac{M}{r^3}+\frac{Q^2}{r^4},
\end{align}
with $r$ the $AdS$ radial variable and $\hat{\tau}$ the periodic Euclidean time. The transverse space spanned by the $x,y$ coordinates will be $\mathbb{R}^2$ for the most part of this work, but we will also examine the case where it is compactified to a flat torus $\mathbb{T}^2$. At finite temperature, the RN black brane has two distinct horizons located at $r=r_{\pm}$ at the two roots satisfying $f(r_{\pm})=0$.  The temperature, chemical potential, and charge density of the black brane are,
\begin{align}
    T=\frac{r^2_{+}\,f'(r_{+})}{4\pi L^2}\,,\quad\mu=\frac{Q}{L^2\, r_{+}},\quad\varrho=\frac{4Q}{L^2}\,.
\end{align}
The periodic identification $\hat{\tau} \sim \hat{\tau}+\frac{1}{T}$ avoids the potential conical singularity at the outer horizon with $r=r_{+}$. In the following, we will work in the grand canonical ensemble, treating $T$ and $\mu$ as our independent variables.

At leading semiclassical order, the background in \eqref{eq:metric_bgr} gives $Z\simeq e^{-I[g^{(b)},A^{(b)}]}$, where $I=I_{bulk}+I_{bdr}$. The free-energy and entropy densities are,
\begin{align}\label{eq:thermo_densities}
	w&=-\frac{T}{\mathcal{V}}\,\ln Z\approx \frac{T}{\mathcal{V}} I[g^{(b)},A^{(b)}]= -\frac{M}{L^4}=\frac{2 M}{L^4}-s\, T-\mu\,\varrho\nn
	s&=-\left(\frac{\partial w}{\partial T}\right)_\mu\approx 4\pi\,\frac{r_{+}^2}{L^2}\,,
\end{align}
with $\mathcal{V}=\int dx\,dy$, the volume of the system on the conformal boundary. The total free energy and entropy are then $W=w\,\mathcal{V}$ and $S=s\,\mathcal{V}$.

At extremality, the inner and outer horizons coalesce at $r_{0}\equiv r_{+}=r_{-}$ with,
\begin{align}
r_0=\frac{1}{\sqrt{3}}\mu\, L^2\,.
\end{align}
In the grand canonical ensemble, the limit $T\to 0$ is taken while keeping the chemical potential $\mu$ fixed. Following this limiting process we can expand the radius of the outer horizon and the mass according to,
\begin{align}
    r_{+}&=r_{0}+\frac{2\pi L^2}{3}T+\frac{2\pi^2 L^4}{9 r_{0}}T^2+\mathcal{O}(T^3)\,,\quad
    M=4\,r_0^3+4\pi  L^2\,r_0^2\,T+\frac{8}{3}\pi^2 L^4r_0 T^2+\mathcal{O}(T^3)\,.
\end{align}
Substituting these expansions into \eqref{eq:thermo_densities} gives the classical low temperature series for the free energy and entropy densities.
\begin{align}
	w&=-\frac{4 r_0^3}{L^4}-4\pi \frac{r_0^2}{L^2}T-\frac{8\pi^2}{3}r_0 T^2+\mathcal{O}(T^3)\,,\nn
	s&=4\pi\frac{r_{0}^2}{L^2}+\frac{16\pi^2}{3} r_0\, T+\mathcal{O}(T^2)\,.
\end{align}

From a geometric point of view, in the near extremal limit the background spacetime \eqref{eq:metric_bgr} develops an infinitely long throat that connects the horizon at $r_{+}$ to the asymptotically $AdS_4$ boundary region. The quantum entropy formalism \cite{Sen:2008vm,Banerjee:2010qc,Sen:2012kpz, Sen:2012cj} motivates asking whether the leading shifts of the near-zero eigenvalues of $\Delta$ can be computed from the throat geometry alone. Since the soft modes localise in the throat as $T\to0$ \cite{Kolanowski:2024zrq}, we first expand the background there.

We introduce the coordinates $\tau$ and $Y$ by,
\begin{align}
    r=r_{+}+\frac{\pi L^2}{3}T(Y-1)\,,\quad
    \hat{\tau}=\frac{\tau}{2\pi T}\,,\quad Y\geq1\,,\quad \tau \sim \tau+2\pi\,,
\end{align}
and then take the scaling limit $T\to 0$, keeping $\tau,\,Y$, $\mu$, and $L$, fixed \cite{Faulkner:2009wj}.
In the near horizon, near extremal limit, the background solution \eqref{eq:metric_bgr} can be expanded in $T$ as,
\begin{align}\label{eq:back_ne}
    ds^2=ds^2_{(0)}+ds^2_{(1)}\,T+\mathcal{O}(T^2)\,,\quad A=A_{(0)}+A_{(1)}\,T+\mathcal{O}(T^2)\,.
\end{align}
Exactly at zero temperature, the inner background is $AdS_2 \times \mathbb{R}^2$ with constant electric field,
\begin{align}\label{eq:bgr_extr}
    ds^2_{(0)}&=\frac{L^2}{6}\left((Y^2-1)d\tau^2+\frac{dY^2}{Y^2-1}\right)+\frac{r_0^2}{L^2}\left(dx^2+dy^2\right)\,,\quad
    A_{(0)}=-i\frac{L}{2\sqrt{3}}(Y-1)d\tau\,.
\end{align}
The radius of the emergent $AdS_2$ is fixed in terms of the $AdS_4$ radius, $L_2=\frac{L}{\sqrt{6}}$.
The first order correction away from extremality reads,
\begin{align}
    ds^2_{(1)}&=\frac{2\pi L^4}{27\,r_0}\left(-(Y-1)^2(2+Y)\,d\tau^2+\frac{2+Y}{(Y+1)^2}\,dY^2\right)+\frac{2\pi}{3}r_0 (Y+1)(dx^2+dy^2)\,,\nn
    A_{(1)}&=i\frac{\pi L^3}{6\sqrt{3}\,r_0}(Y^2-1)\,d\tau\,.
    \end{align}
In principle, the radial variable $Y$ should be cut off at some large radial distance $Y_0\ll \frac{r_0}{L^2}\frac{1}{T}$ for the expansion \eqref{eq:back_ne} to be well-defined \cite{Iliesiu:2022onk}. Moreover, the matched eigenvalue is independent of the arbitrary choice of $Y_0$ within the overlap.

\section{Zero modes of the extremal background}\label{sec:Zero_modes}
In this section and the next, we will consider the case in which the transverse space spanned by $x$ and $y$ is $\mathbb{T}^2$, with a finite volume $\mathcal{V}$. This is a widely studied setup and the conclusions with respect to semi-classical thermodynamics of black holes are well established \cite{Turiaci:2023wrh}. We deal with this setting first, before focusing on our main topic, which is black branes with non-compact horizons, since most of the results and observations can be used with some alterations to that case as well.

To approach the eigenvalue problem near extremality, it is useful to imagine two overlapping regions of the background spacetime \cite{Banerjee:2023quv, Iliesiu:2022onk}. Specifically, as we discussed in the previous section, on the one side we have the near horizon, or inner region. The $AdS_2\times M$ behaviour of the extremal inner region points to universal corrections in thermodynamics. On the other side, we have the outer region which connects to the asymptotic AdS boundary at infinity. The inner region is described more conveniently in terms of the $(Y,\,\tau)$ coordinates introduced above, whereas the outer region is described in terms of the original variables $(r,\hat{\tau})$. We will also find it convenient to work hereafter with a shifted variable $r$, which runs from zero to infinity. We substitute $r\to r+r_+$ in our background \eqref{eq:metric_bgr}.

The low temperature expansion is singular. We assume that the eigenvalue and the inner and outer profiles admit expansions in $T$. We match the large-$Y$ asymptotics of the inner profile to the small-$r$ asymptotics of the outer profile in the overlap $1\ll Y\ll r_0/(L^2T)$. Here we focus on the leading profiles of modes for which $\lambda \to 0$ as we approach extremality.

\subsection{Zero modes in the inner region}\label{subsec:Zero_inner}

The extremal near horizon geometry  \eqref{eq:bgr_extr}, admits three types of zero modes in the metric-gauge field sector \cite{Sen:2012kpz, Sen:2012cj, Iliesiu:2022onk, Banerjee:2023quv}: Schwarzian modes, translational modes and $U(1)$ modes. All of these modes are fluctuations generated by combinations of large diffeomorphisms and $U(1)$ gauge transformations, which additionally satisfy the gauge fixing conditions \eqref{eq:gauge_cond}. For individual Fourier modes we use the indefinite Hermitian form,
\begin{align*}
(U,V)_C\equiv\langle CU^\ast,V\rangle\,,
\end{align*}
with $C$ the charge conjugation matrix of Section~\ref{sec:one_loop_gen}. Complex conjugation in the first argument pairs opposite Fourier phases in the bilinear \eqref{eq:bilin_def}. The three families are mutually orthogonal in $(\, ,\,)_C$ and have normalisable radial profiles. Upon imposing these properties, it is straightforward to derive their explicit form, which we review below.

To make our notation clear, we use $\{\mu, \nu,\ldots\}$ for four-dimensional spacetime indices ,$\{a, b, \ldots\}$ for $AdS_2$ indices and $\{i,j,\ldots\}$ are reserved for transverse directions in either $\mathbb{T}^2$ or $\mathbb{R}^2$.

\paragraph{Schwarzian modes.}
The Schwarzian modes, which are tensorial with respect to the $AdS_2$ factor of the near horizon extremal background, read,
\begin{align}\label{eq:Sch_mode}
   \delta (ds^2)_{Sch.}&= h^{(n)}_{ab}dx^a dx^b =\mathcal{L}_{\xi_{(n)}}g_{ab}\,dx^a dx^b=2\,g_{c(a}\nabla_{b)}\,\xi_{(n)}^c \,dx^a dx^b\nn
   &=e^{i n \tau}\left(\frac{Y-1}{Y+1}\right)^\frac{n}{2}\left(-d\tau^2+2 i\frac{d\tau dY}{Y^2-1}+\frac{dY^2}{(Y^2-1)^2}\right)\,,\quad 
\end{align}
$n=2,3,\cdots$, along with their complex conjugates ${h_{a b}^{(n)\ast}}$. These modes are generated by large diffeomorphisms $\xi_{(n)}=\xi^a_{(n)}\partial_a$, with
\begin{align}\label{eq:Sch_diffeo}
    \xi^Y_{(n)}=\frac{3}{L^2(n^2-1)}\Theta_{(n)}(n+Y)\,,\quad \xi^\tau_{(n)}=\frac{i}{n} \partial_Y\xi^Y_{(n)}\,,\quad \Theta_{(n)}=\,e^{i n \tau}\left(\frac{Y-1}{Y+1}\right)^{\frac{n}{2}} \,, 
\end{align}
supplemented with a $U(1)$ gauge transformation
\begin{align}
\chi_{(n)}=\frac{\sqrt{3}}{2L n(n^2-1)}\frac{1+n-n^2+Y}{Y+1}\Theta_{(n)}\,,
\end{align}
so that the total generated gauge field fluctuation is zero. The diffeomorphism $\xi$ is non-normalisable\footnote{By this, we mean that $\int d^4 x\sqrt{g}\xi^{\mu\ast}\xi_\mu$ diverges.} but $h^{(n)}_{\mu\nu}$ has finite norm. Moreover, one can check that $\xi$ generates the asymptotic symmetry of $AdS_2$, i.e the Virasoro/Witt algebra. The diffeomorphisms with $n=0,\pm1$ generate the bulk isometries of $AdS_2$ and  thus lead to a zero metric fluctuation. This follows by rescaling $\xi_{(n)}$ in \eqref{eq:Sch_diffeo} by $n(n^2-1)$ before setting $n=0,\pm1$.

\paragraph{Translational modes.}
The local translation symmetry of the transverse spaces we consider gives rise to vector modes on $AdS_2$. They are the counterpart of the rotational modes of $AdS_2\times S^2$, which are associated to the $SO(3)$ symmetry of the sphere \cite{Iliesiu:2022onk}. For a locally flat horizon they take the form,
\begin{align}\label{eq:Transl_mode}
    \delta (ds^2)_{tr.}=2\,h^{(n)}_{a i}dx^a dx^i=2\, c_{(n) i}\,v_{(n)a}\,dx^a dx^i\,,
\end{align}
where,
\begin{align}
   v_{(n)}&=d\Theta_{(n)}\,,\quad c^i_{(n)}=const.\,,\quad n=1,2,\cdots\,,\nn
   c_{(n) i}&\equiv\delta_{ij}\,c^j_{(n)}\,,
\end{align}
with vanishing Maxwell perturbation, along with their complex conjugates. These modes are generated by a large diffeomorphism,
\begin{align}\label{eq:xi_transl}
   T_{(n)}=T^i_{(n)} \partial_i=c^i_{(n)}\frac{L^2}{r_0^2}\, \Theta_{(n)}\,\partial_i\,,
\end{align}
which, apart from the $AdS_2$-dependent factor $\Theta_{(n)}$, is just a translation in the transverse space.

Upon reduction on $\mathbb{T}^2$, the diffeomorphisms \eqref{eq:xi_transl} act as large gauge transformations of the two Kaluza--Klein gauge fields, $B^i_a=(L^2/r_0^2)\delta^{ij}h_{aj}^{(n)}=\partial_a T^i_{(n)}$. The corresponding charges are the two components of the momentum along the brane. The displacements at the boundary of $AdS_2$ thus play the role of phase modes for the two Kaluza--Klein gauge fields (see also \cite{Moitra:2018jqs} for a discussion in the context of spherical horizons).

Let us briefly comment on the case of rotations in the transverse space. Formally, the coordinate transformation $x \to x+\xi$, with $\xi=\Theta_{(n)}\, \varepsilon_{ij}x^i \partial^j$ and $\varepsilon_{ij}$ the transverse space Levi-Civita tensor, generates a metric zero mode. The generator $\xi$ and the resulting metric perturbation are both linear in $x^i$. On the flat torus, this dependence is incompatible with the periodic identifications. On $\mathbb R^2$, the resulting perturbation is outside the delta-normalisable plane wave family considered in Section \ref{sec:part_function}.

\paragraph{U(1) modes.}
The $U(1)$ gauge field vector modes at extremality are also generated by a combination of gauge transformation with gauge parameter $\Lambda_{(n)}$ and coordinate transformations generated by $G_{(n)}=G_{(n)}^a \partial_a$. For the chosen $\Lambda_{(n)}$, we choose $G_{(n)}$ so that the resulting perturbation satisfies both gauge conditions \eqref{eq:gauge_cond} simultaneously,
\begin{align}
	G_{(n)}^Y&=\frac{2\sqrt{3}n}{L(7n-6)(n-1)}(Y+1)\,\Theta_{(n)},\quad G_{(n)}^\tau=\frac{i}{n}\partial_Y G_{(n)}^Y\,,\nn
	\Lambda_{(n)}&=\frac{1}{n-1}\,\Theta_{(n)}\,.
\end{align}
The resulting perturbation is trivially orthogonal to the translation modes. To make it orthogonal to the Schwarzian modes \eqref{eq:Sch_mode} as well, we form the linear combination,
\begin{align}\label{eq:Gauge_mode}
	\delta A_{(n)}=d\Lambda_{(n)}+\mathcal{L}_{G_{(n)}}A\,,\quad  h^{(n)U(1)}_{ab}=\mathcal{L}_{G_{(n)}}g_{ab}-\frac{2 L}{\sqrt{3}}\frac{n(n+1)}{7n-6}h^{(n)}_{ab}
\end{align}
for $n=1,2,\cdots$, along with their $CV^\ast$ pairs.\footnote{For $n=1$, one must combine the terms in each field before taking the limit.}

For each mode, both $V$ and $CV^\ast$ have zero eigenvalue, and we can build the linearly independent pairs $\frac{V+CV^\ast}{2}$, $\frac{V-CV^\ast}{2i}$ with real metrics and imaginary gauge fields. It is straightforward to rescale the fluctuations so that the orthonormality condition \eqref{eq:normalisation} is satisfied. 


The three families above are generated by large diffeomorphisms and $U(1)$ gauge transformations of the extremal throat, so gauge invariance accounts for their vanishing eigenvalues there. Their profiles obey the gauge conditions, and hence their generators satisfy $\mathcal{F}\mathcal{T}\Xi=0$ on the throat. The Schwarzian mode illustrates the role of the domain: the metric fluctuation has finite norm even though its generator is non-normalisable. For a nonzero fluctuation to be pure gauge in the full spacetime, an admissible parameter would have to generate it and solve the corresponding equation with regularity at the horizon and the gauge parameter boundary conditions at the $AdS_4$ boundary. Section~\ref{sec:one_loop_gen} assumes the absence of such residual gauge transformations.

\subsection{Zero modes in the outer region}\label{subsec:zero_out}
 
In this section we determine the leading outer profiles by solving the gauge-fixed fluctuation equations on the full extremal Reissner–Nordström–AdS black-brane background at $T=0$, $k=0$ and $\lambda=0$. In the outer region at fixed $r>0$, the Matsubara frequencies $\omega_n$ tend to zero, so all harmonics in a given sector obey the same leading static equations. We impose vanishing sources at the $\mathrm{AdS}_4$ boundary and select the outer solutions by matching their small $r$ asymptotics to the large $Y$ asymptotics of the throat modes in Section \ref{subsec:Zero_inner}. The resulting profiles supply the outer data for the perturbative calculation of the eigenvalue shifts at small $T$ and $k$.

A fixed interval in the coordinate $Y$ has finite proper length in the throat and a coordinate width of order $L^2T$ in the radius $r=\frac{\pi L^2}{3}T(Y-1)$. The modes inside the $AdS_2$ throat retain their dependence on $n$ at fixed $(Y,\tau)$. As we shall see, for the translational and $U(1)$ families, the matching data for different $n$ differ only by an overall factor, giving a common leading outer radial profile within each family. On the other hand, for the Schwarzian family, the leading matching condition is independent of $n$, and fixing the remaining coefficients requires matching to the subleading inner solution.

The construction of the leading outer profiles parallels the static step of the hydrodynamic expansion for finite-temperature branes \cite{Donos:2022uea,Donos:2022www}. We use the Euclidean continuation of an infinitesimal boost in the translational sector. In the $U(1)$ sector we vary the background temperature at fixed chemical potential. For the Schwarzian mode, the leading outer profile probes the quadratic departure from extremality. Compensating coordinate transformations and shifts of the gauge potential enforce the gauge conditions and remove the induced boundary sources.

\paragraph{Translational modes.}
For the translational modes in the outer region, we have the ansatz,
\begin{align}\label{eq:Outer_tr}
\delta (ds^2)=e^{i\omega_n \hat{\tau}}\left(2\,h_{\hat{\tau} x}^O(r)\,d\hat{\tau}\, dx+2\,h_{r x}^O(r)\,dr\, dx\right)\,,\quad \delta A=e^{i\omega_n \hat{\tau}}\delta a_x^O(r)\,dx\,,
\end{align}
where $\omega_n=2\pi nT$ are the Matsubara frequencies, and we fix the inner normalisation by taking $c^i_{(n)}=\delta^i_x$ in \eqref{eq:Transl_mode}. Matching to this order $\mathcal{O}\left(T^0\right)$ inner mode gives $h^O_{\hat\tau x}=T(h^O_{\hat\tau x(0)}+\mathcal O(T))$, with analogous expansions for $h^O_{rx}$ and $\delta a_x^O$. The fluctuation therefore vanishes as $T\to0$ at fixed $r>0$, while it retains a finite profile at fixed $(Y,\tau)$ in the throat. Factoring out $T$ gives the static coefficients that solve the gauge-fixed $\lambda=0$ equations in the exterior of the extremal geometry.

For this ansatz, the only nontrivial gauge condition at leading order is the $x$ component of \eqref{eq:gauge_cond}. More specifically, it gives a decoupled first order ODE which is solved by,
\begin{align}\label{eq:out_tran_rx}
 h^O_{r x(0)}(r)=\frac{c_{rx}}{r^2 (r^2 + 4\, r\, r_0 + 6\, r_0^2)}\,,
\end{align}
leaving $h^O_{\hat\tau x(0)}$ and $\delta a^O_{x(0)}$ to be determined from the equations of motion and the boundary conditions. Matching the leading $r\to 0$ behaviour of $h^O_{r x(0)}(r)$ to the leading $Y\to\infty$ behaviour of $h^I_{r x(0)}(r)$ fixes,
\begin{align}\label{eq:tr_M_1}
   c_{rx}=6\,r_0^2\,n\,\pi\,\frac{L^2}{3}\,.
\end{align}

The coupled second-order equations for $h^O_{\hat\tau x(0)}$ and $\delta a^O_{x(0)}$ admit four independent solutions with one of them being a constant shift $\delta a^O_{x(0)}=c_x$. We construct two further solutions by taking Lie derivatives of the extremal background along $\xi=v_\tau x\,\partial_{\hat\tau}+v_x\hat\tau\,\partial_x$. We use $\xi$ locally to generate the static outer profiles, impose horizon regularity on the inner solution, and match the perturbations in the overlap. The fourth solution contains logarithmic terms and has $\delta a^O_{x(0)}\sim r^{-2}$ near $r=0$, which is incompatible with the inner expansion at this order. The retained outer profiles therefore take the form,
\begin{align}\label{eq:out_transl_lead}
 h^O_{\hat{\tau} x(0)}=\mathcal{L}_\xi g_{\hat{\tau}x},\quad\delta a^O_{x(0)}= \mathcal{L}_\xi A_{x}+c_{x}\,.
\end{align}
The Dirichlet conditions select the Euclidean boost $v_x=-v_\tau$ and fix $c_x= \frac{i\sqrt{3}r_0 }{L}v_\tau$. Matching to the inner mode then gives,
\begin{align}\label{eq:tr_M_2}
    v_\tau= \frac{-2in\pi L^2}{r_0^2}\,.
\end{align}

\paragraph{Schwarzian and U(1) modes.}
The Schwarzian and $U(1)$ branches are both captured by the following scalar-sector ansatz in the outer region,
\begin{align}
    \delta (ds^2)&=e^{i\omega_n \hat{\tau}}\left(h^O_{\hat{\tau}\hat{\tau}}(r)d\hat{\tau}^2+2h^O_{\hat{\tau}r}(r)d\hat{\tau}dr+h_{rr}^O(r)dr^2+h_{xx}^O(r)(dx^2+dy^2)\right)\,,\nn
    \delta A&=e^{i\omega_n \hat{\tau}}\left(\delta a^O_{\hat{\tau}}(r)d\hat{\tau}+\delta a^O_r(r)dr\right)\,.
\end{align}
We expand the outer perturbations in $T$ and fix their overall power of $T$ by matching to the corresponding throat mode. At leading static order, the Maxwell and the $\hat\tau$ component of the metric gauge conditions in \eqref{eq:gauge_cond} form a closed first-order system for $\delta a^O_{r(0)}$ and $h^O_{\hat\tau r(0)}$ yielding,
\begin{align}\label{eq:ar_htr}
    \delta a^O_{r(0)}(r)=\frac{c_{r}}{r^2 (r^2 + 4\, r\, r_0 + 6\, r_0^2)}\,,\quad h^O_{\hat{\tau}r(0)}(r)=\frac{-i\sqrt{3}\,r_0^2\, c_r+2\,L\,(r+r_0)\,c_{\hat{\tau}r}}{2\,L(r+r_0)r^2 (r^2 + 4\, r\, r_0 + 6\, r_0^2)}\,.
\end{align}

The equations of motion yield a coupled system of ODEs which is second order for $h^O_{xx(0)}$, $\delta a^O_{\hat{\tau}(0)}$ and first order for $h^O_{\hat{\tau}\hat{\tau}(0)}$, $h^O_{rr(0)}$. For the $U(1)$ branch, the required solutions can be constructed by varying the background with respect to $T$ and $\mu$ and applying the diffeomorphism $\xi=c_{\hat\tau\hat\tau}\,\hat\tau\,\partial_{\hat\tau}+c_{xx}(x\,\partial_x+y\,\partial_y)$. We then impose the $r$ component of \eqref{eq:gauge_cond} by adding an auxiliary radial diffeomorphism $\xi_{\rm aux}=\xi_{\rm aux}^r(r)\partial_r$. Since the background metric is diagonal and $A=A_{\hat\tau}(r)d\hat\tau$, this static diffeomorphism generates neither a $\hat\tau r$ metric component nor a radial Maxwell component. Therefore, it leaves both profiles in \eqref{eq:ar_htr} unchanged. For example,
\begin{align}
    h^O_{\hat{\tau}\hat{\tau}(0)}=\mathcal{L}_{\xi}g_{\hat{\tau}\hat{\tau}}+\delta_T g_{\hat{\tau}\hat{\tau}}\,\delta T+\delta_\mu g_{\hat{\tau}\hat{\tau}}\,\delta \mu+\mathcal{L}_{\xi_{aux}}g_{\hat{\tau}\hat{\tau}}\,.
\end{align}
The radial gauge condition gives a second-order inhomogeneous equation for $\xi_{\rm aux}^r(r)$, with source determined by $c_{\hat\tau\hat\tau}$, $c_{xx}$, $\delta\mu$ and $\delta T$. Before imposing the endpoint conditions, its homogeneous solutions contain two integration constants and generate radial diffeomorphisms that preserve the gauge conditions locally.


Imposing Dirichlet conditions at infinity on $h^O_{\hat\tau\hat\tau(0)}$, $h^O_{xx(0)}$ and $\delta a^O_{\hat\tau(0)}$ gives $c_{\hat\tau\hat\tau}=c_{xx}=-\delta\mu/\mu$ corresponding to an infinitesimal dilatation at infinity. On the other hand, the radial gauge-fixing equation gives $\xi_{\rm aux}^r=-c_{\hat\tau\hat\tau}r+\cdots$ near the boundary. At extremality, the $\delta\mu$ variation combined with this dilatation reduces to a radial diffeomorphism, which can be absorbed into the compensator by using the combination $\xi_{\rm aux}^r+c_{\hat{\tau}\hat{\tau}}\,r$. In terms of the original $\xi_{\rm aux}^r$, the regular near-horizon expansion gives $\xi_{\rm aux}^r(0)=-8\pi L^2\delta T/21$ and $(\xi_{\rm aux}^r)'(0)=-c_{\hat\tau\hat\tau}+2\pi L^2\delta T/(147r_0)$.

Matching to the Schwarzian mode \eqref{eq:Sch_mode} requires our outer solution to start at order $T^2$, and matching the mixed metric component gives $2c_{\hat{\tau} r}L=i r_0(\sqrt{3}c_r+8\pi^2 L^3 r_0) $. The leading inner mode also fixes the leading small $r$ behaviour of the diagonal metric components. In particular, since $d\tau=2\pi T\,d\hat\tau$, the $-d\tau^2$ term in the large $Y$ limit of \eqref{eq:Sch_mode} requires $h^O_{\hat\tau\hat\tau(0)}\to-4\pi^2$ in the small $r$ limit. The quadratic departure from extremality supplies this constant and the corresponding $r^{-4}$ term in $h^O_{rr(0)}$. Further coefficients are determined by matching to the subleading inner solution.

For the $U(1)$ mode, matching to \eqref{eq:Gauge_mode} requires the outer solution to start at order $T$. The precise asymptotic matching leads to the conditions,
\begin{align}
    \delta T=\frac{14\sqrt{3}n}{L(7n-6)},\quad c_{\hat{\tau}r}=\frac{8 i\sqrt{3}L n\pi r_0^3}{7n-6},\quad c_{r}=\frac{16L^2n\pi r_0^2}{7n-6}\,.
\end{align}

\section{Eigenvalues near extremality}\label{sec:near_extrem}

We first consider a black brane with the transverse directions compactified on a torus $\mathbb{T}^2$ of fixed size. The transverse momenta are discrete, with a finite spacing as $T\to0$ allowing us to focus on the homogeneous soft modes at $k=0$. As in the $AdS_2\times S^2$ case \cite{Iliesiu:2022onk,Banerjee:2023quv}, a small nonzero temperature lifts the zero modes of the limiting throat and regulates their contribution to the one-loop determinant. Here we compute the leading temperature correction to their eigenvalues. In Section \ref{sec:part_function} we will consider the case of non-compact horizons where small momentum modes have to be taken into account.

Let $V^I_{(0)}=(h^I_{(0)},\delta A^I_{(0)})^T$ denote an inner zero mode, as we discussed in Section \ref{subsec:Zero_inner}. At small $T$, we expand the mode as $V^I=V^I_{(0)}+T\, V^I_{(1)}+\mathcal O(T^2)$, the operator as $\Delta=\Delta_{(0)}+T\, \Delta_{(1)}+\mathcal O(T^2)$, and the eigenvalue as $\lambda=T\, \lambda_{(1)}+\mathcal O(T^2)$. Writing $\mathcal{S}_C[U,V]=\mathcal{S}[CU^\ast,V]$ for the corresponding surface term, the first-order eigenvalue equation gives,
\begin{align}\label{eq:eig_eq}
&\Delta_{(0)}\,V^I_{(1)}+\Delta_{(1)}V^I_{(0)}=\lambda_{(1)} V^I_{(0)}\Rightarrow\nn
&\left( V^I_{(0)},\Delta_{(0)}V^I_{(1)}\right)_C+\left( V^I_{(0)},\Delta_{(1)}V^I_{(0)}\right)_C=\lambda_{(1)} \left( V^I_{(0)},V^I_{(0)} \right)_C \Rightarrow\nn
&\left(\Delta_{(0)} V^I_{(0)},V^I_{(1)}\right)_C +\mathcal{S}_C[V^I_{(0)},V^I_{(1)}]+\left( V^I_{(0)},\Delta_{(1)} V^I_{(0)}\right)_C =\lambda_{(1)} \left( V^I_{(0)},V^I_{(0)}\right)_C \Rightarrow\nn
&\mathcal{S}_C[V^I_{(0)},V^I_{(1)}]+\left( V^I_{(0)},\Delta_{(1)}V^I_{(0)}\right)_C =\lambda_{(1)} \left( V^I_{(0)},V^I_{(0)}\right)_C\,.
\end{align}
To move from the second to the third line we have used \eqref{eq:herm_cond}, and in the last line we used that $V^I_{(0)}$ is a zero mode. Horizon regularity removes the surface contribution at $Y=1$ in $\mathcal{S}_C$. The large-$Y$ contribution is evaluated in the overlap with the exterior, where the surface term can be nonzero. The leading eigenvalue shift can therefore depend on full geometry data. A similar point was raised in \cite{Bac:2026eqj, Despontin:2026xzg} for the case of three dimensional gravity.

Appendix \ref{app:Surf} gives the details of the surface-term calculation. As we explained in Section \ref{subsec:zero_out}, the large $Y$ data of $V^I_{(1)}$ that enter $\mathcal{S}_C$ are fixed by the small $r$ behaviour of $V^O_{(0)}$. For the Schwarzian modes \eqref{eq:Sch_mode}, matching gives $h^I_{xx(1)}=O(Y^{-1})$, so the large $Y$ surface contribution vanishes and \eqref{eq:eig_eq} yields,
\begin{align}\label{eq:Sch_eig}
    \lambda_{Sch.}=\frac{n\pi\,T}{r_0}+\mathcal{O}(T^2),\quad n=2,3,\cdots\,.
\end{align}
For the translation modes \eqref{eq:Transl_mode} with $c^i_{(n)}=\delta^i_x$, and the $U(1)$ modes \eqref{eq:Gauge_mode}, the surface terms are respectively
\begin{align}\label{eq:s_terms}
    \mathcal{S}_{tr.}=\frac{10\,n^2\pi}{r_0}\,,\quad \mathcal{S}_{U(1)}=-\frac{944\, n^2 \pi\, r_0}{3\,L^2\,(7n-6)^2}\,.
\end{align}
Combining these surface terms with the bulk matrix elements and dividing by the corresponding mode norms in \eqref{eq:eig_eq} gives,
\begin{align}\label{eq:eig_Tr_U1}
    \lambda_{tr.}=\frac{6\,n\,\pi \,T}{r_0}+\mathcal{O}(T^2),\quad \lambda_{U(1)}=\frac{7\,n\,\pi\,T}{r_0}+\mathcal{O}(T^2)\,,\quad n=1,2,\cdots\,.
\end{align}

As a check on \eqref{eq:Sch_eig} and \eqref{eq:eig_Tr_U1}, we compute the quadratic action for the homogeneous modes in Appendix~\ref{app:homogeneous}. For the Schwarzian modes we recover the coefficient of the linear term in the specific heat at fixed charge density. For the translational and $U(1)$ modes the surface terms in \eqref{eq:s_terms} are needed to recover the zero-temperature momentum and charge susceptibilities, respectively.

The eigenvalue expansion assumes that both $T$ and $nT$ are small. Determining the upper end of the soft-mode spectrum at finite $T$ requires solving the eigenvalue problem on the full geometry. For example, in the rotating BTZ geometry \cite{Kolanowski:2024zrq,Acito:2025hka,Bac:2026eqj}, normalisability and the asymptotic boundary conditions restrict the soft modes to a finite range of $n$. Near extremality, the upper bound scales as $1/T$, so the number of admissible modes diverges as $T\to0$.

We follow the usual prescription of taking the regularised infinite product of the leading-order eigenvalues. As Appendix \ref{app:Pit} illustrates, corrections that are subleading at each fixed $n$ can accumulate as the number of modes grows. The coefficient of $\log T$ can therefore differ from that obtained by taking the low temperature limit of the exact finite product.

We use zeta-function regularisation \cite{Elizalde:1994gf,Dunne:2007rt}. For a discrete spectrum with eigenvalues $\lambda_i$ of multiplicity $d_i$, the spectral zeta function is,
\begin{align}\label{eq:zeta_reg_1}
    \zeta(s)=\sum_i\frac{d_i}{(\lambda_i/\mu_r^4)^s}\,,
\end{align}
and the zeta-regularised one-loop determinant is defined from the relation,
\begin{align}\label{eq:zeta_reg_2}
    \mathrm{log}( \mathrm{det}(\Delta/\mu_r^4))=-\partial_s\zeta(0)\,.
\end{align}
Applying this formula for all the (lifted) zero modes, we find,
\begin{align}
  \mathrm{log}(\mathrm{det}(\Delta^{\mathbb{T}^2}_{n.z.}/\mu_r^4))&=2(\zeta_R(0)-1)\,\mathrm{log}\left(\frac{\pi\, T}{r_0\mu_r^4}\right)+4\,\zeta_R(0)\,\mathrm{log}\left(\frac{6\pi\, T}{r_0\mu_r^4}\right) +2\,\zeta_R(0)\,\mathrm{log}\left(\frac{7\pi\, T}{r_0\mu_r^4}\right)\,,
\end{align}
where $\zeta_R$ is the analytically continued Riemann zeta function. Substituting $\zeta_R(0)=-\frac{1}{2}$,
\begin{align}\label{eq:1_loop_torus}
   \mathrm{log}(\mathrm{det}(\Delta^{\mathbb{T}^2}_{n.z.}/\mu_r^4)) =-6\,\mathrm{log}\left(\frac{ T}{\mu\,L^2\,\mu_r^4}\right)\,.
\end{align}
We note that in the above expressions we cannot trust terms of order $\mathcal{O}(T^0)$, and for this reason, terms such as $\sim\partial_s\zeta_R(0)$ have been omitted. The one-loop partition function has the power law scaling,
\begin{align}
    Z_{ph}^{\mathbb{T}^2}|_{z.m.}\sim \left(\frac{T}{\mu\, L^2\,\mu_r^4}\right)^3
\end{align}
at small $T$, due to the nearly zero modes.

\section{Nearly zero modes and the one-loop partition function}\label{sec:part_function}

The homogeneous modes considered in Section \ref{sec:near_extrem} give a leading nonanalytic contribution to the total free energy that is independent of the torus volume. Their contribution to the free-energy density therefore vanishes in the infinite-area limit in which $\mathbb{T}^2$ decompactifies to $\mathbb{R}^2$. For a noncompact horizon, the transverse momentum $\vec{k}$ is continuous, and modes with arbitrarily small nonzero momentum must be included. By translation invariance, the fluctuations carry a plane-wave factor $e^{i\vec{k}\cdot\vec{x}}$. We focus on the branches that approach the extremal throat zero-mode subspace as $k=|\vec{k}|\to0$.


At extremality, these ``dressed'' modes $V^{(n,\vec{k})}_{n.z.}$ will acquire nonzero eigenvalues $\lambda_{k}$, due to the finite momentum. We calculate their precise eigenvalues in the extremal throat at zero temperature and for all values of $k$ in subsection \ref{subsec:Finite_k} below. In the small $k$ regime, we have $\lambda_k\to 0$, hence they are nearly zero modes of the extremal background. 

At fixed Matsubara index $n$, the contribution of the dressed nearly zero modes to the one-loop determinant at extremality is finite in the infrared. In particular, if a mode has e.g. $\lambda_k\sim k^a$ where $a$ is some real number, its contribution to $\mathrm{log}\left( \mathrm{det}\Delta\right)$ will be $\sim\int_0^\varepsilon dk\,k\,\log(k^a)$, for small k, which is finite. Nevertheless, we expect that, moving slightly away from extremality, these modes will introduce a nonanalytic temperature dependence in the partition function. We calculate the relevant eigenvalues in the small $k$ and small $T$ regime in subsection \ref{subsec:T_k_corr}, and their contribution to the one-loop partition function in subsection \ref{sec:One_loop_res}.

\subsection{Dressed modes at extremality}\label{subsec:Finite_k}

For the dressed Schwarzian modes $h^{(n,\vec{k})}_{\mu\nu}=e^{i \vec{k} \cdot \vec{x}}h^{(n)}_{\mu\nu}$, with $h^{(n)}_{\mu\nu}$ given by \eqref{eq:Sch_mode}, we have
\begin{align}
\Delta_{hh(0)}^{\mu\nu,\rho\sigma}h^{(n,\vec{k})}_{\rho\sigma}=\frac{k^2 L^2}{4 r_0^2}h^{(n,\vec{k})\mu\nu}\,,\quad \Delta_{Ah(0)}^{\mu ,\rho\sigma}h^{(n,\vec{k})}_{\rho\sigma}=0\,,
\end{align}
and the gauge fixing conditions \eqref{eq:gauge_cond} hold. The same relations are true for the dressed transverse translational mode, $h^{(n,\vec{k})}_{a i}=e^{i \vec{k} \cdot \vec{x}}v_{(n)a}\, \ves_{ij}\,\hat{k}^j$. Thus, for both modes, the eigenvalue is
\begin{align}\label{eq:k_Sch}
    \lambda_k=\frac{k^2 L^2}{4 r_0^2}\,.
\end{align}
Both modes have positive norm in the Hermitian form $(\, ,\,)_C$. For eigenmodes $V_1$ and $V_2$, applying \eqref{eq:compl_cond} to $CV_1^\ast$ and $V_2$ gives $(\lambda_2-\lambda_1^\ast)(V_1,V_2)_C=0$.

The dressed $U(1)$ modes $V_{U(1)}$ are given by \eqref{eq:Gauge_mode} times $e^{i \vec{k}\cdot\vec{x} }$ and satisfy conditions \eqref{eq:gauge_cond}. The dressed longitudinal translational mode with $h^{(n,\vec{k})}_{a i}=e^{i \vec{k} \cdot \vec{x}}v_{(n)a}\, \hat{k}_i$ and zero gauge field  satisfies (trivially) only the second of the gauge fixing conditions \eqref{eq:gauge_cond}. In order for it to obey the first one as well, we modify it by adding a gauge field part,  $V_{tr.\parallel}=\begin{pmatrix}h_{tr.\parallel}\nn \delta A_{tr.\parallel} \end{pmatrix}$ with $\delta A_{tr.\parallel}=\frac{2i}{\sqrt{3}}\frac{k\, L^3}{r_0^2}e^{i \vec{k} \cdot \vec{x}}v_{(n)}$. Then, it is straightforward to check that
\begin{align}\label{eq:long_mixing}
    \Delta_{(0)}V_{U(1)}&=\frac{k^2 L^2}{4 r_0^2}V_{U(1)}-\frac{7i\sqrt{3}\,k}{L(7n-6)}\,V_{tr.\parallel}\,,\nn
    \Delta_{(0)}V_{tr.\parallel}&=\frac{2k^2 L^2}{ r_0^2}V_{tr.\parallel}-\frac{i\sqrt{3}(7n-6)\,k\, L}{4 r_0^2}\,V_{U(1)}\,,
\end{align}
 and so, at nonzero $k$, the modes $V_{U(1)},\,V_{tr.\parallel}$ are coupled. The corresponding eigenvalues and eigenvectors $V_{\pm}=V_{U(1)}+\alpha_{\pm,k}V_{tr.\parallel}$ of $\Delta_{(0)}$ will be,
\begin{align}\label{eq:long_fin_k}
    \lambda_{\pm,k}&=\frac{k L^2}{8\,r_0^2}\left(9\,k\pm 7\,\sqrt{k^2-k_\ast^2}\right)\,,\nn
    \alpha_{\pm,k}&= \frac{7 i  L}{2\sqrt{3}\, (7n-6)}\left(k\pm \sqrt{k^2-k_\ast^2}\right)\,,\nn
    k_\ast&=\sqrt{\frac{48}{7}}\frac{r_0}{L^2}\,.
\end{align}


For $k>k_\ast$ the two eigenvalues are real and distinct, so $(V_-,V_+)_C=0$. Evaluating the norms gives $(V_+,V_+)_C<0$ and $(V_-,V_-)_C>0$. For $0<k<k_\ast$ the eigenvalues form a complex-conjugate pair. Each mode then has zero norm, while their mutual pairing $(V_-,V_+)_C$ is nonzero. At $k=k_\ast$ the two modes coalesce into a single eigenvector of zero norm. The longitudinal block therefore has no complete eigenbasis at this value of $k$, which has zero measure in the planar momentum integral. A similar coalescence was observed in \cite{Liu:2023jvm} at the boundaries referred to there as ``bubble walls''.

\subsection{Dressed modes near extremality}\label{subsec:T_k_corr}

At extremality and small $k$, the Schwarzian and transverse translational eigenvalues scale as $k^2$, while the coupled longitudinal eigenvalues scale as $k$. To balance these momentum corrections against the linear temperature shifts found in Section \ref{sec:near_extrem}, we take $T\to0$ with $k^2/T$ fixed for the Schwarzian and transverse translational modes and $q=k/T$ fixed for the coupled longitudinal sector. We expand the throat eigenmodes according to,
\begin{align}
V^I=e^{i\vec{k}\cdot \vec{x}}\left(V^I_{(0)}+T\,V^I_{(1)}+\mathcal{O}(T^2)\right)\,,
\end{align}
with $V^I_{(0)}$ the leading extremal zero modes and $V^I_{(1)}$ the first correction, which now includes the leading effects from both $k$ and $T$. The operator $\Delta$ and the eigenvalues can be expanded in a similar manner.

For the Schwarzian modes, adding the temperature shift in \eqref{eq:Sch_eig} to the momentum shift in \eqref{eq:k_Sch} gives,
\begin{align}\label{eq:dr_S}
    \lambda_{Sch.}=\frac{n\,\pi\, T}{r_0}+\frac{k^2 L^2}{4\,r_0^2}+\mathcal{O}(T^2)\,.
\end{align}
For the dressed transverse translational modes given by \eqref{eq:Transl_mode} with $c_i=\ves_{ij}\hat{k}^j$ the situation is similar, and combining \eqref{eq:eig_Tr_U1} and \eqref{eq:k_Sch}, we find
\begin{align}\label{eq:dr_Tr}
    \lambda_{tr.\,\perp}=\frac{6\,n\,\pi\, T}{r_0}+\frac{k^2 L^2}{4\,r_0^2}+\mathcal{O}(T^2)\,.
\end{align}

The terms linear in $k$ in  \eqref{eq:long_mixing} mix the dressed $U(1)$ and longitudinal translational modes. For $k=qT$, this mixing enters at the same order as the temperature shifts and we write the leading throat profile as,
\begin{align}\label{eq:VI0}
V^I_{(0)}=\alpha_{U(1)}\,V^I_{U(1)}+\alpha_{tr.\parallel}\,V^I_{tr.\parallel}\,,
\end{align}
where $V^I_{U(1)},\,V^I_{tr.\parallel}$ are precisely the modes of section \ref{subsec:Zero_inner} and the $\alpha$'s are coefficients to be determined. Following similar steps as in \eqref{eq:eig_eq}, we can take the inner product of the perturbed eigenvalue equation once with $V^I_{U(1)}$ and once with $V^I_{tr.\parallel}$, to find,
\begin{align}\label{eq:eig_coupled}
    \mathcal{S}_C[V^I_{U(1)},V^I_{(1)}]+\left( V^I_{U(1)},\Delta_{(1)}V^I_{(0)}\right)_C=\lambda_{(1)} \left( V^I_{U(1)},V^I_{(0)}\right)_C\,,\nn
    \mathcal{S}_C[V^I_{tr.\parallel},V^I_{(1)}]+\left( V^I_{tr.\parallel},\Delta_{(1)}V^I_{(0)}\right)_C=\lambda_{(1)} \left( V^I_{tr.\parallel},V^I_{(0)}\right)_C\,.
\end{align}
Horizon regularity leaves only the large $Y$ contribution to the surface terms in \eqref{eq:eig_coupled}. For both modes, the outer fluctuation at fixed $r>0$ starts at order $T$ and we write $V^O=T V^O_{(0)}+O(T^2)$. Since $k=qT$ and $\lambda=O(T)$, terms proportional to $k$ or $\lambda$ first enter the outer equations at order $O(T^2)$. Therefore, $V^O_{(0)}$ obeys the static equations of Section \ref{subsec:zero_out}, and matching to \eqref{eq:VI0} gives,
\begin{align}\label{eq:VO0}
V^O_{(0)}=\alpha_{U(1)}\,V^O_{U(1)}+\alpha_{tr.\parallel}\,V^O_{tr.\parallel}\,,
\end{align}
For given amplitudes in $V^I_{(0)}$, matching fixes $V^O_{(0)}$, whose small $r$ expansion in turn determines the large $Y$ coefficients of $V^I_{(1)}$ that enter the surface terms in \eqref{eq:eig_coupled}. At $k=0$ the radial boundary terms pair components within each sector, and the two static profiles in \eqref{eq:VO0} belong to the scalar and vector sectors, respectively. Using the surface terms computed in Appendix \ref{app:Surf} gives,
\begin{align}
\mathcal{S}_C[V^I_{U(1)},V^I_{(1)}]=\alpha_{U(1)}\,\mathcal{S}_{U(1)}\,,\quad \mathcal{S}_C[V^I_{tr.\parallel},V^I_{(1)}]=\alpha_{tr.\parallel}\,\mathcal{S}_{tr.}\,,
\end{align}
with the surface terms given in \eqref{eq:s_terms}. Putting everything together, we obtain the homogeneous system,
\begin{align}
    \begin{pmatrix}
      \frac{8n r_0(-29n\pi+21 r_0\lambda_{(1)})}{3L^2(7n-6)^2}+\mathcal{S}_{U(1)}  & \frac{14 i \sqrt{3} n q}{(7n-6)L} \nn
      -\frac{14 i \sqrt{3} n q}{(7n-6)L} &\frac{2n^2\pi}{r_0}-2n\lambda_{(1)}+\mathcal{S}_{tr.} 
    \end{pmatrix}
    \begin{pmatrix}
    \alpha_{U(1)}\nn \alpha_{tr.\parallel}
    \end{pmatrix}
    =
    \begin{pmatrix}
    0\nn 0
    \end{pmatrix}\,.
\end{align}
After restoring all factors of $T$ and defining $k_c=n\pi T/\sqrt{21}$, its two nontrivial solutions can be written explicitly as,
\begin{align}\label{eq:coupled_sol}
	\lambda_\pm
	&=\frac{\sqrt{21}}{2r_0}
	\left(13k_c\pm\sqrt{k_c^2-k^2}\right)+O(T^2)\,,\nn
	\left(\frac{\alpha_{U(1)}}{\alpha_{tr.\parallel}}\right)_\pm
	&=\frac{iL(7n-6)}{2\sqrt{7}\,r_0}\,
	\frac{k_c\pm\sqrt{k_c^2-k^2}}{k}\,,
\end{align}

From \eqref{eq:coupled_sol} it follows that, taking $k\to 0$ and keeping $T$ fixed, we see that the ``plus'' mode becomes the usual $U(1)$ mode, while the ``minus'' one becomes the translational mode, with respective eigenvalues $\frac{7n\pi T}{r_0}$ and $\frac{6n\pi T}{r_0}$, in agreement with \eqref{eq:eig_Tr_U1}. Both eigenvalues tend to zero in either order, but the limiting eigenvectors depend on which limit is taken first. Taking $T\to0$ first, the two branches approach different linear combinations of the zero modes with $\left(\frac{\alpha_{U(1)}}{\alpha_{tr.\parallel}}\right)_{\pm}=\mp\frac{ L(7n-6)}{2\sqrt{7}r_0}$, in agreement with the small $k$ limit of the eigenmode \eqref{eq:long_fin_k}.

For $k<k_c$, the two eigenvalues are real and distinct. The corresponding eigenmodes are orthogonal, with $V_+$ of negative norm and $V_-$ of positive norm. To the order considered here, the two branches coalesce at $k=k_c$, leaving a single independent eigenvector of zero norm. For $k>k_c$, the eigenvalues form a complex conjugate pair, $\lambda_-=\lambda_+^\ast$. Each eigenmode has zero norm, and their mutual inner product is nonzero. The same coalescence occurs in \eqref{eq:long_fin_k}, where the complex pair lies on the low momentum side of the threshold.

\subsection{Relation to Lorentzian hydrodynamics}\label{subsec:hydro}

For positive Matsubara frequencies $\omega_n=2\pi nT$, the results \eqref{eq:dr_S}, \eqref{eq:dr_Tr} and \eqref{eq:coupled_sol} take the form,
\begin{align}\label{eq:soft_hydro}
	2\,r_0\,\lambda_{Sch.}&=\omega_n+D_{\ves}\,k^2+\cdots\,,\nn
	\frac{r_0}{3}\,\lambda_{tr.\,\perp}&=\omega_n+D_{\Pi}\,k^2+\cdots\,,\nn
	\frac{2\,r_0^2}{21}\,\lambda_+\lambda_-&=\omega_n^2+c_s^2\,k^2+\cdots\,,
\end{align}
where,
\begin{align}\label{eq:hydro_coeff}
	D_{\ves}=\frac{L^2}{2\,r_0}\,,\quad
	D_{\Pi}=\frac{L^2}{12\,r_0}\,,\quad
	c_s^2=\frac{1}{2}\,.
\end{align}
The ellipses denote subleading terms in the respective low temperature scalings introduced in subsection \ref{subsec:T_k_corr}, namely $k^2\sim T$ for the Schwarzian and transverse translational modes, and $k\sim T$ for the coupled longitudinal modes. In the coupled longitudinal sector we consider the product $\lambda_+\lambda_-$, since its vanishing is the condition for the two-mode operator to admit a zero eigenvalue.

The quadratic action in Appendix \ref{app:soft_finite_k} gives a complementary interpretation of \eqref{eq:soft_hydro}. The spatial term in the transverse action is proportional to the shear viscosity $\chi_{\Pi\Pi}D_\Pi$. In the longitudinal sector the term $-i\varrho_0\dot\Phi\,\partial_i u^i$ in \eqref{eq:soft_action_L_position} gives $c_s^2=\varrho_0^2/(\chi_{\varrho\varrho}\chi_{\Pi\Pi})$ after integrating out the phase at nonzero Matsubara frequency.

At $\lambda=0$, the fluctuation equations on the physical gauge slice reduce to the linearised Einstein--Maxwell equations. Under the retarded continuation $\omega_n\to-i\omega$, regularity at the Euclidean horizon gives the ingoing condition at the Lorentzian horizon. This can be seen directly from the factor $r^{n/2}$ in \eqref{eq:nh_exp_long}, which continues to $r^{-i\omega/(4\pi T)}$. The boundary metric and gauge-field sources still vanish, so a nontrivial solution of the continued problem is a quasinormal mode \cite{Son:2002sd}. To relate the Euclidean determinant to quasinormal frequencies \cite{Denef:2009kn}, we apply this continuation to the leading factors in \eqref{eq:soft_hydro} and find their zeros at,
\begin{align}\label{eq:hydro_disp}
	\omega_{diff.}&=-i\,D_{\ves}\,k^2\,,\nn
	\omega_{shear}&=-i\,D_{\Pi}\,k^2\,,\nn
	\omega_{sound}^{\pm}&=\pm c_s\,k\,.
\end{align}
The two diffusivities and the sound speed in \eqref{eq:hydro_coeff} agree with the zero-temperature limits obtained from Lorentzian hydrodynamics \cite{Moitra:2020dal,Arean:2020eus}. The agreement of the shear diffusivity with hydrodynamics provides a direct check on the matching to the exterior, since the surface term in \eqref{eq:s_terms} contributes to the coefficient of $\omega_n$ relative to that of $k^2$ in \eqref{eq:dr_Tr}. We derived \eqref{eq:soft_hydro} at fixed positive integer $n$, so the accuracy of the continued pole locations depends on the size of the omitted terms near each zero.

It is worth emphasising that the existence of quasinormal modes whose frequencies vanish in the extremal limit does not, in general, imply the existence of nearly zero eigenvalues of the Euclidean fluctuation operator. A simple illustration is provided by a neutral scalar field of generic conformal dimension $\Delta>1/2$ in an $AdS_2$ black hole background. Its quasinormal frequencies are given by \cite{Faulkner:2011tm},
\begin{align}
	\omega_j=-2\pi i T(j+\Delta)\,,\qquad j=0,1,\ldots\,,
\end{align}
and therefore approach the origin as $T\to 0$. On the other hand, the spectrum of the corresponding Euclidean operator $-\nabla^2+m^2$ is continuous and given by \cite{Sen:2012kpz},
\begin{align}
	\lambda(p)=\frac{1}{L_2^2}
	\left[p^2+\left(\Delta-\frac12\right)^2\right]\,,
	\qquad p\geq 0\,,
\end{align}
where $m^2L_2^2=\Delta(\Delta-1)$. In particular, the Euclidean spectrum remains gapped in the extremal limit.

One might wonder whether the situation is different for hydrodynamic modes, whose frequencies are guaranteed to vanish in the long wavelength limit as a consequence of conservation laws. An instructive example in this respect is provided by the neutral Schwarzschild--$AdS_4$ black brane. In this case, the hydrodynamic spectrum contains both a shear diffusion mode and a pair of sound modes, with dispersion relations \cite{Miranda:2008vb},
\begin{align}
	\omega_{\mathrm{shear}}&=-i\frac{k^2}{4\pi T}+\ldots\,,\nn
	\omega_{\mathrm{sound}}^\pm&=\pm\frac{k}{\sqrt{2}}-i\frac{k^2}{8\pi T}+\ldots\,.
\end{align}
In particular, all three frequencies approach the origin as $T\to0$ with $k/T\ll1$ held fixed.

On the Euclidean side, however, scale invariance and the absence of any additional scale in the dual thermal state imply that the eigenvalues of the fluctuation operator must take the form,
\begin{align}
	\lambda_{n,j}(k,T)=\frac{1}{L^2}\mathcal{F}_{n,j}\left(\frac{k}{T}\right)\,,
\end{align}
where $j$ labels the radial eigenmodes. Thus, in precisely the same limit in which the hydrodynamic frequencies approach zero, the Euclidean eigenvalues are temperature independent. Moreover, the absence of normalisable gravitational zero modes in this geometry has been established in \cite{Chrusciel:2017dpp}.\footnote{For any given spatial momentum, one can periodically identify the spatial directions with appropriate periods and apply Theorem~A of \cite{Chrusciel:2017dpp} to the resulting toroidal black hole.}

The existence of normalisable Euclidean fluctuations whose eigenvalues vanish in the low temperature, long wavelength limit and whose leading dispersion relations reproduce the hydrodynamic poles upon analytic continuation is therefore a non-trivial property of the near-extremal Reissner--Nordstr\"om black brane. In particular, it cannot be inferred from the existence of hydrodynamics alone.

\subsection{One-loop results}\label{sec:One_loop_res}
We now evaluate the soft-mode contribution to the one-loop free-energy density by integrating the eigenvalue logarithms from \eqref{eq:soft_hydro} over planar momenta and summing over the allowed Matsubara harmonics in each tower.

To apply \eqref{eq:zeta_reg_1}, \eqref{eq:zeta_reg_2} to the case of an $\mathbb{R}^2$ extremal horizon, we must first discretise the spectrum, compactifying the transverse space to a torus, and then send the torus radii to infinity. The two discrete sums over momenta that will appear in $\zeta$ become
$\sum_{i,j}\to\frac{\mathcal{V}}{(2\pi)^2}\int d^2 k$, where $\mathcal{V}=\int dx dy$ is the infinite spatial volume. Taking also into account that for each eigenvalue we have a two-fold degeneracy, we introduce
\begin{align}
    \zeta(s)=2\frac{\mathcal{V}}{(2\pi)^2}\mu_r^{4s}\sum_{n\geq n_{\min}}\int d^2k\,\frac{1}{\lambda^s_{n,k}}
\end{align}
for each family, where $n_{\min}$ is its first positive Matsubara harmonic.

We follow the prescription of Section \ref{sec:near_extrem} and evaluate the regularised product of the leading soft eigenvalues. For the Schwarzian and transverse translational modes, \eqref{eq:soft_hydro} gives $\lambda_{n,k}\propto\omega_n+Dk^2$, where $D$ is the diffusivity of the channel. The twofold degeneracy at each positive $n$ cancels the factor of $1/2$ in $\log Z=-\tfrac12\log\det\Delta$. At fixed $n$, the logarithmic contribution to $\log Z/\mathcal V$ comes from the lower endpoint of the momentum integral,
$$
-\int_{|\mathbf k|<k_m}\frac{d^2k}{(2\pi)^2}
\log\!\left(\frac{\omega_n+Dk^2}{T_0}\right)
=
\frac{\omega_n}{4\pi D}\log\!\left(\frac{\omega_n}{T_0}\right)
+\text{terms analytic in }\omega_n\,,
$$
where $k_m$ is a fixed momentum cutoff within the small-momentum regime, and $T_0$ is a fixed reference scale. Using $\omega_n=2\pi nT$, the regularised sum over $n\geq n_{\min}$ gives the logarithmic contribution of a diffusive channel,
$$
\left.\frac{\log Z_D}{\mathcal V}\right|_{T\log T}
=
\frac{T}{2D}
\left[\zeta_R(-1)-\frac{n_{\min}(n_{\min}-1)}{2}\right]
\log\!\left(\frac{T}{T_0}\right).
$$
The subtraction removes the harmonics $1\leq n<n_{\min}$. For the two diffusive channels in \eqref{eq:soft_hydro}, the Schwarzian tower has $D=D_\varepsilon$ and $n_{\min}=2$, while the transverse translational tower has $D=D_\Pi$ and $n_{\min}=1$, as follows from \eqref{eq:Sch_eig} and \eqref{eq:eig_Tr_U1}. Their respective weights are thus $\zeta_R(-1)-1$ and $\zeta_R(-1)$.

For the coupled longitudinal modes, the product $\lambda_+\lambda_-$ is proportional to $\omega_n^2+c_s^2k^2$. The lower endpoint of the momentum integral now gives a term proportional to $\omega_n^2\,\log(\omega_n/T_0)$. Its Matsubara sum could therefore give a $T^2\log T$ term in $\log Z$, one power of $T$ higher than in the diffusive channels. The coefficient of this term vanishes since the sound tower starts at $n=1$ and $\zeta_R(-2)=0$.

Using $w=-T\log Z/\mathcal V$ and $\zeta_R(-1)=-1/12$, we obtain the logarithmic contribution to the grand canonical free-energy density,
\begin{align}\label{eq:free_energy_log}
	\left.w_{\rm n.z.}\right|_{T^2\log T}
	&=\frac{T^2}{24}\left(\frac{13}{D_\varepsilon}+\frac{1}{D_\Pi}\right)\log\left(\frac{T}{T_0}\right)
	=\frac{19}{12\sqrt{3}}\,\mu\,T^2\log\left(\frac{T}{T_0}\right)\,,
\end{align}
where the second equality uses the diffusivities in \eqref{eq:hydro_coeff}. We take $T_0=\mu L^2\mu_r^4$ as in Section \ref{sec:near_extrem} and the contribution to the specific heat at constant chemical potential reads
\begin{equation}
	\left.c_\mu\right|_{\mathrm{n.z.}}=-T\left(\partial_T^2 w_{\mathrm{n.z.}}\right)_\mu=\frac{T}{12}\left(\frac{13}{D_\varepsilon}+\frac{1}{D_\Pi}\right)\log\left(\frac{T_0}{T}\right)+\mathcal{O}(T)\,.
\end{equation}
Within this approximation, the nearly zero modes give a positive contribution to the specific heat at sufficiently low temperatures, logarithmically enhanced relative to the classical contribution, which is linear in $T$.

\section{Numerical checks}\label{sec:numerics}
In Sections \ref{sec:near_extrem} and \ref{sec:part_function} we obtained the leading soft-mode eigenvalues at small $T$ and $k$ by matching the throat perturbations to the exterior of the extremal brane. We now test these predictions by solving the Euclidean eigenvalue problem numerically on the full near-extremal Reissner–Nordström brane\footnote{For a previous numerical computation of Euclidean eigenvalues in full four dimensional black hole geometries, see \cite{Kolanowski:2024zrq}.}. At fixed $T$, Matsubara harmonic $n$ and momentum $k$, we integrate the regular solutions outwards from the horizon and the source-free solutions inwards from the AdS boundary. The allowed values of $\lambda$ are those for which the fields and their first radial derivatives match at an intermediate radius $r_m$.

Translation invariance along the brane allows us to expand the fluctuations in plane waves. By rotational symmetry we may take the wave vector along $x$. Reflection symmetry under $y\to-y$ then separates the fluctuations into two decoupled sectors. The longitudinal ansatz is,
\begin{align}
    \delta (ds^2)&=e^{ i\omega_n \hat{\tau}+ik x}\left(h_{\hat{\tau}\hat{\tau}}d\hat{\tau}^2+2ih_{\hat{\tau}r}d\hat{\tau}dr+2h_{\hat{\tau}x}d\hat{\tau}dx+2ih_{rx}drdx+h_{rr}dr^2+h_{xx}dx^2+h_{yy}dy^2\right),\nn
    \delta A&=e^{i\omega_n \hat{\tau}+ik x}\left(i\,\delta a_{\hat{\tau}}d\hat{\tau}+\delta a_rdr+i\,\delta a_{x}dx\right)\,.
\end{align}
This sector contains the Schwarzian mode as well as the two branches that arise when the \(U(1)\) mode mixes with the translation along \(x\) at nonzero $k$, as shown in Section \ref{subsec:Finite_k}. The translation along $y$ lies in the transverse sector, for which we write,
\begin{align}
    \delta (ds^2)&=e^{i\omega_n \hat{\tau}+ik x}\left(2ih_{\hat{\tau}y}\,d\hat{\tau}dy+2h_{ry}\,drdy+2ih_{xy}\,dx\,dy\right)\,,\nn
    \delta A&=e^{i\omega_n \hat{\tau}+ik x}\delta a_{y}\,dy\,.
\end{align}
All the functions appearing depend on the shifted radial variable $r$, for which the horizon sits at $r=0$. Complex conjugation followed by the reflection $(\hat\tau,x)\mapsto(-\hat\tau,-x)$ preserves both the background and the Fourier factor. We extract a factor of $i$ from each component with an odd total number of $\hat\tau$ and $x$ indices. With this convention the radial equations have real coefficients for real $\lambda$, so the radial functions can be chosen real. Recall that we are after perturbations that satisfy the eigenvalue equation $\Delta V=\lambda V$ along with the gauge fixing conditions \eqref{eq:gauge_cond}.

In the longitudinal sector at nonzero Matsubara frequency, the $U(1)$ gauge condition determines $\delta a_{\hat\tau}$, while the $\hat\tau$ and $r$ diffeomorphism gauge conditions together determine $h_{\hat\tau\hat\tau}$ and $h_{rr}$. After eliminating these three fields, the remaining $x$ gauge condition contains a radial derivative of $h_{rx}$. Combining this condition with the eigenvalue equations gives an algebraic relation for $h_{rx}$. Eliminating it leaves six coupled second-order equations for $h_{\hat{\tau}r}$, $h_{\hat{\tau}x}$, $h_{xx}$, $h_{yy}$, $\delta a_r$ and $\delta a_x$.

 For $n>0$, the regular solutions have the following expansions near $r=0$,
\begin{align}\label{eq:nh_exp_long}
 &h_{\hat{\tau}r}=r^{\frac{n}{2}-1}\mathcal{O}(r^0),\,h_{\hat{\tau}x}=r^{\frac{n}{2}}\left(c_{\hat{\tau}x}+\mathcal{O}(r)\right),\,h_{xx}=r^{\frac{n}{2}}\left(c_{xx}+\tilde{c}_{xx}\,r+\mathcal{O}(r^2)\right)\,,\nn
 &h_{yy}=r^{\frac{n}{2}}\left(c_{yy}+\mathcal{O}(r)\right),\,\delta a_r=r^{\frac{n}{2}-1}\left(c_{r}+\mathcal{O}(r)\right),\,\delta a_x=r^{\frac{n}{2}}\left(c_{x}+\mathcal{O}(r)\right)\,.
\end{align}
The coefficients of all the terms not appearing explicitly above are fixed in terms of the six independent constants $c_{\hat{\tau}x},\,c_{xx},\,\tilde{c}_{xx},\,c_{yy},\,c_{r},\,c_x$. At fixed $n>0$, the singular branch has $-n/2$ in place of $n/2$ in the radial powers. As we discussed in section \ref{subsec:hydro}, the expansions \eqref{eq:nh_exp_long} are the Euclidean continuation $\omega\to i\, \omega_n$ of the real time, ingoing boundary conditions near the horizon.

Near the boundary $r\to\infty$, we have six different asymptotic behaviours defined by the exponents,
\begin{align}\label{eq:set_exp}
    s^\pm_1=\frac{1}{2}\left(\pm\sqrt{1-2 L^2 \lambda}+1\right),\,s^\pm_2=\frac{1}{2}\left(\pm\sqrt{9-16 L^2\lambda}-1\right),\,s^\pm_3=\frac{1}{2}\left(\pm\sqrt{33-16 L^2\lambda}-1\right)\,.
\end{align}
Normalisability with respect to the bilinear \eqref{eq:bilin_def} dictates the conditions $\mathrm{Re}(s_1)>\frac{1}{2}$ and $\mathrm{Re}(s_2),\mathrm{Re}(s_3)>-\frac{1}{2}$. These inequalities are satisfied only by the $s_i^{+}$ fall-offs and, therefore, we proceed by setting the coefficients of the slower fall-offs $s_i^-$ to zero. The normalisable solutions then have the expansions below,
\begin{align}
    h_{\hat{\tau}r}&=r^{-s^+_1-4}\mathcal{O}(r^0)+r^{-s^+_2-3}\mathcal{O}(r^0)+r^{-s^+_3-3}\mathcal{O}(r^0)\,,\nn
    h_{\hat{\tau}x}&=r^{-s^+_1-1}\left(d_{\hat{\tau}x,1}+\mathcal{O}(r^{-1})\right)+r^{-s^+_2}\left(d_{\hat{\tau}x,2}+\mathcal{O}(r^{-1})\right)+r^{-s^+_3-2}\mathcal{O}(r^0)\,,\nn
    h_{xx}&=r^{-s^+_1-1}\mathcal{O}(r^{0})+r^{-s^+_2}\left(d_{xx}+\mathcal{O}(r^{-1})\right)+r^{-s^+_3}\mathcal{O}(r^0)\,,\nn
     h_{yy}&=r^{-s^+_1-1}\mathcal{O}(r^{0})+r^{-s^+_2}\mathcal{O}(r^{0})+r^{-s^+_3}\mathcal{O}(r^0)\,,\nn
      \delta a_{r}&=r^{-s^+_1-3}\left(d_{r,1}+\mathcal{O}(r^{-2})\right)+r^{-s^+_2-6}\left(d_{r,2}+\mathcal{O}(r^{-2})\right)+r^{-s^+_3-6}\left(d_{r,3}+\mathcal{O}(r^{-2})\right)\,,\nn
      \delta a_x&=r^{-s^+_1}\mathcal{O}(r^{0})+r^{-s^+_2-3}\mathcal{O}(r^{0})+r^{-s^+_3-5}\mathcal{O}(r^{0})\,.
\end{align}
Once again, we only show the terms defining the six constants of integration $d_{\hat{\tau}x,1}$, $d_{\hat{\tau}x,2}$, $d_{xx}$, $d_{r,1},$, $d_{r,2}$ and $d_{r,3}$. The remaining coefficients in the expansion are fixed by imposing the eigenvalue equation. 

At fixed $n$ and $k$, our longitudinal solutions have six free constants of integration at the horizon and six at the AdS boundary. Since the radial equations are linear and homogeneous, we may set one of those constants to unity. Matching the six functions and their first derivatives at an intermediate point $r=r_m$ gives twelve equations for the eleven remaining constants and the eigenvalue $\lambda$.

We will treat the transverse sector in a similar manner. The eigenvalue equation yields four second order ODEs and the $y$ component gauge fixing condition fixes the first derivative $h^\prime_{ry}$ in terms of undifferentiated metric functions. This allows us to solve the eigenvalue system for $h_{ry}$ algebraically, leaving us with a coupled system of three second order ODEs for the remaining functions.

Near the horizon, we obtain the regular expansions,
\begin{align}
   h_{\hat{\tau}y}=r^{\frac{n}{2}}\left(c_{\hat{\tau}y}+\mathcal{O}(r)\right),\, h_{xy}=r^{\frac{n}{2}}\left(c_{xy}+\mathcal{O}(r)\right),\,\delta a_y=r^{\frac{n}{2}}\left(c_y+\mathcal{O}(r)\right)\,,
\end{align}
with all coefficients fixed in terms of the integration constants $c_{\hat{\tau}y},\,c_{xy},\,c_y$. The normalisable boundary expansion involves the exponents $s_1=s_1^+$ and $s_2=s_2^+$ defined in \eqref{eq:set_exp}. The $s_1$ fall-off carries the Maxwell amplitude $d_y$, while the $s_2$ fall-off carries two independent metric amplitudes, $d_{\hat\tau y}$ and $d_{xy}$,
\begin{align}
     h_{\hat{\tau}y}&=r^{-s^+_1-1}\mathcal{O}(r^{0})+r^{-s^+_2}\left(d_{\hat{\tau}y}+\mathcal{O}(r^{-2})\right),\nn h_{xy}&=r^{-s^+_1-3}\mathcal{O}(r^0)+r^{-s^+_2}\left(d_{xy}+\mathcal{O}(r^{-2})\right),\nn\delta a_y&=r^{-s^+_1}\left(d_y+\mathcal{O}(r^{-2})\right)+r^{-s^+_2-3}\mathcal{O}(r^{0})\,,
\end{align}
with all other coefficients fixed by these amplitudes. In parallel with the longitudinal case, the horizon and asymptotic expansions each supply three free constants of integration. After fixing the overall normalisation, matching the three transverse fields and their first radial derivatives at $r_m$ gives six equations for the five remaining amplitudes and $\lambda$.

\begin{figure}[h!]
\centering
\includegraphics[width=0.75\textwidth]{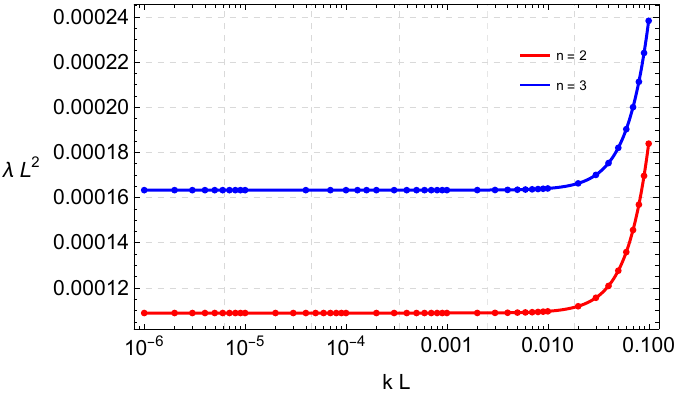}
\caption{Plot of the $n=2,3$ Schwarzian modes for $T\,L=10^{-4},\,\mu\,L=10$.  The solid lines correspond to the analytic expression \eqref{eq:dr_S} and the solid circles to the numerical results.}
\label{fig:Schw}
\end{figure}

In Figure \ref{fig:Schw} we plot the eigenvalues of the two lowest-lying Schwarzian modes, with $n=2,\,3$, at chemical potential $\mu\,L=10$ and temperature $T\,L=10^{-4}$, as a function of the wavevector modulus $k$.

\begin{figure}[h!]
\centering
\includegraphics[width=0.75\textwidth]{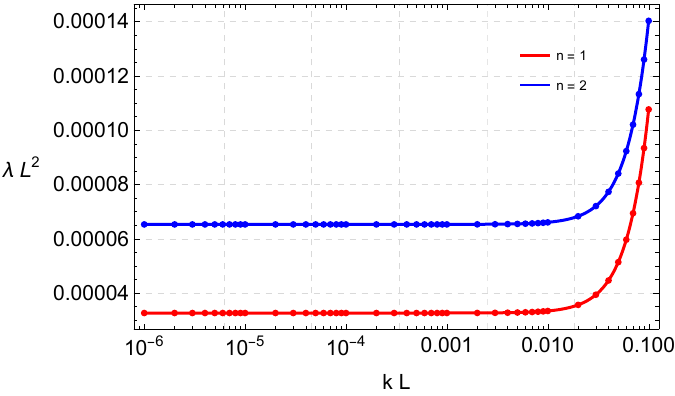}
\caption{Plot of the $n=1,2$ transverse translational modes for $T\,L=10^{-5},\,\mu\,L=10$. The solid lines correspond to the formula \eqref{eq:dr_Tr} and the filled circles to the numerical results.}
\label{fig:Transv}
\end{figure}

Figure \ref{fig:Transv} shows the eigenvalues of the transverse translational modes, with $n=1,\,2$, at chemical potential $\mu\,L=10$ and temperature $T\,L=10^{-5}$, as a function of $k$.

The numerical results are in excellent agreement with the analytic expressions \eqref{eq:dr_S} and \eqref{eq:dr_Tr} for the eigenvalues of the Schwarzian and transverse translational modes, respectively. In particular, while the coefficient of $nT$ is six times larger for the transverse translational modes, the two families exhibit the same leading dependence on the spatial momentum. As can be seen from \eqref{eq:soft_hydro}, the relative coefficients of $nT$ and $k^2$ in the eigenvalues of each family provide an independent numerical determination of the corresponding diffusivities, in agreement with \eqref{eq:hydro_coeff}.

\begin{figure}[h!]
\centering
\includegraphics[width=0.48\textwidth]{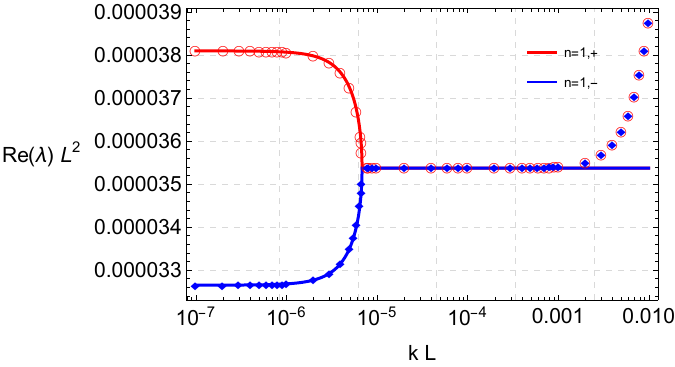}\hfill\includegraphics[width=0.48\textwidth]{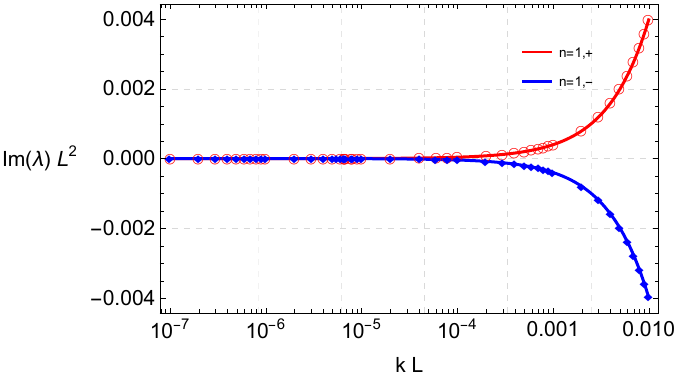}

\vspace{0.1cm}

\includegraphics[width=0.48\textwidth]{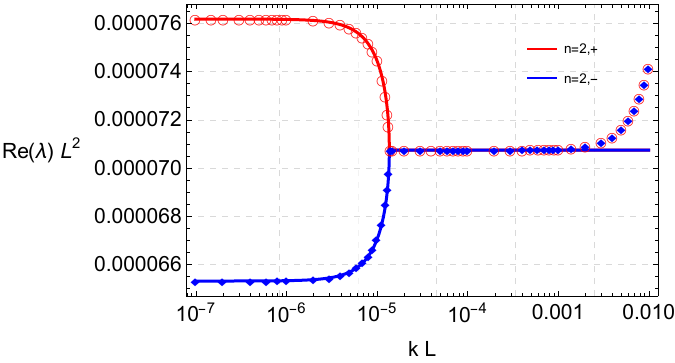}\hfill\includegraphics[width=0.48\textwidth]{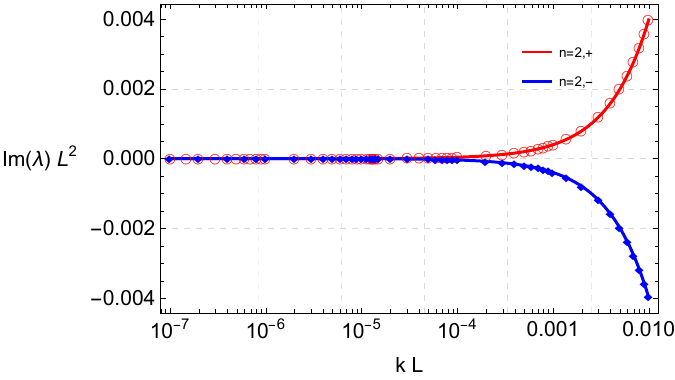}
\caption{Plot of the $n=1,\,2$ $U(1)$ (``+'') and longitudinal translational (``-'') modes at $T\,L=10^{-5},\,\mu\,L=10$. The red and blue solid lines correspond to the two solutions \eqref{eq:coupled_sol}. The empty red circles are the numerical results for the $U(1)$ mode and the blue diamonds those for the longitudinal translational mode.}
\label{fig:Longit}
\end{figure}

In Figure \ref{fig:Longit} we plot the (real and imaginary parts of the) eigenvalues of the $n=1,2$ longitudinal translational (``minus") and $U(1)$ (``plus") modes, at chemical potential $\mu\,L=10$ and temperature $T\,L=10^{-5}$, as a function of $k$. We observe that the analytical expressions \eqref{eq:coupled_sol} accurately reproduce the numerical results for the real part of the eigenvalues, up to wavevectors $k\,L\sim10^{-3}$, whereas the agreement between the imaginary parts is found for even larger $k$. We can clearly see the branch point $k_c=n\pi T/\sqrt{21}$ at which the $U(1)$ and longitudinal translational modes coalesce and above which the eigenvalues acquire a nonzero imaginary part, with $\lambda_{+}^\ast=\lambda_{-}$.

\begin{figure}[h!]
\centering
\includegraphics[width=0.48\textwidth]{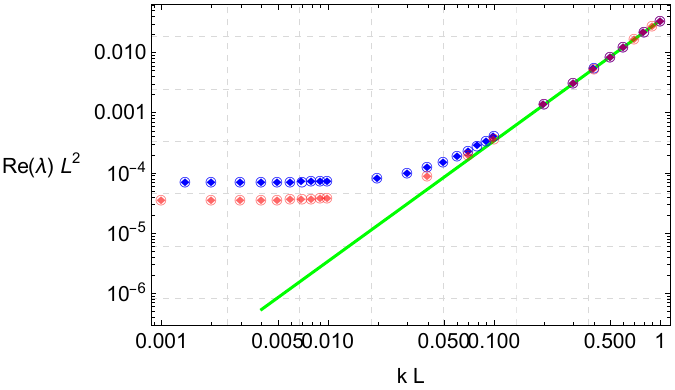}\hfill\includegraphics[width=0.48\textwidth]{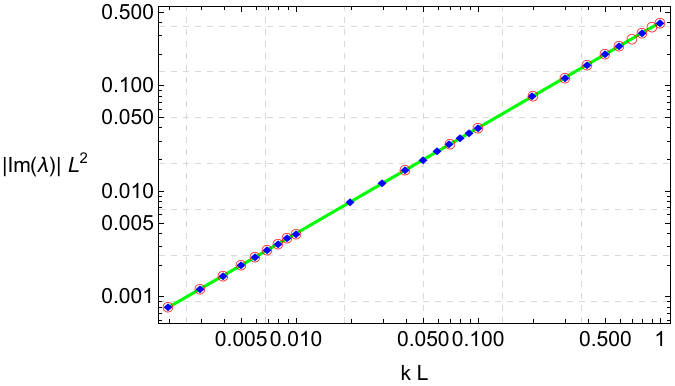}
\caption{Plot of the $n=1,\,2$ $U(1)$ and longitudinal translational modes at $T\,L=10^{-5},\,\mu\,L=10$, for larger values of $k$. The green solid line in both panels is the analytic prediction \eqref{eq:long_fin_k}. In the left panel, the red circles ($U(1)$) and diamonds (longitudinal translational) are the numerical results for the $n=1$ Matsubara modes and the corresponding blue ones are those for $n=2$. In the right panel, the red circles correspond to the $n=1$ modes and the blue diamonds to the $n=2$ modes.}
\label{fig:Large_k}
\end{figure}

Let us finally comment on the departure of the real parts of the eigenvalues in Figure~\ref{fig:Longit} from \eqref{eq:coupled_sol} as we increase $k$. We obtained \eqref{eq:coupled_sol} by taking $T\to0$ at fixed $k/T$. For $k>k_c$ the real parts of the two eigenvalues agree and, to this order, are independent of $k$. On the other hand, at fixed nonzero $k$ we expect the eigenvalues to approach \eqref{eq:long_fin_k} as $T\to0$. For $k<k_\ast$ the real part of the latter is quadratic in $k$. Comparing the two expressions, we find that the contributions,
\begin{align*}
	\frac{13 n\pi T}{2r_0}\,,\qquad \frac{9L^2 k^2}{8r_0^2}\,,
\end{align*}
are of the same order when $(kL)^2\sim52\pi n r_0 T/9$. For the parameters of Figures~\ref{fig:Longit} and~\ref{fig:Large_k}, equating the two gives $kL\simeq0.032$ for $n=1$ and $kL\simeq0.046$ for $n=2$. The increase of the real parts already visible in Figure~\ref{fig:Longit} is consistent with the $k^2$ dependence of \eqref{eq:long_fin_k}.

The behaviour of the imaginary parts is different. Expanding the two expressions formally for $k_c\ll k\ll k_\ast$ we find in both cases $|\mathrm{Im}\,\lambda_\pm|\simeq\sqrt{21}\,k/(2r_0)$, accounting for the agreement over a wider range of momenta in Figure~\ref{fig:Longit}. In Figure~\ref{fig:Large_k} we see that, as the momentum increases, the two Matsubara harmonics approach the same extremal curve on each branch.

\section{Discussion}\label{sec:Discuss}
The connection with hydrodynamics is already visible in the static outer profiles of the translational modes. At zero spatial momentum, either polarisation can be constructed in the exterior from an infinitesimal boost of the extremal brane, just as a uniform velocity perturbation is introduced in the hydrodynamic expansion. At small nonzero momentum, the longitudinal velocity perturbation participates in sound propagation, while the transverse one diffuses. The shear channel illustrates how the same matching calculation determines a hydrodynamic decay rate and a contribution to the one-loop free energy.

For a homogeneous tower with $\lambda_n\propto nT$, an overall rescaling of the eigenvalues leaves the coefficient of $\log T$ unchanged. At finite momentum, matching to the exterior fixes the relative coefficients of $\omega_n$ and $k^2$ in the transverse translational eigenvalue. The resulting shear diffusivity $D_\Pi$ sets the pole after continuation to real frequency, while the Euclidean momentum integral gives a contribution proportional to $1/D_\Pi$.

For each diffusive channel, the diffusivity fixes the logarithmic contribution from the momentum integral at a given Matsubara frequency. Which frequencies enter the determinant is a separate question about the modes of the extremal throat. The transverse translational tower already contains a physical fluctuation at $n=1$. In the Schwarzian sector, the $n=1$ reparametrisation generates an isometry of $AdS_2$, so the first positive harmonic that produces a fluctuation is $n=2$. This difference of a single positive harmonic accounts for the distinct numerical weights of $1/D_\varepsilon$ and $1/D_\Pi$ in the $T^2\log(T/T_0)$ term.

Our calculation determines the $T^2\log T$ contribution to the free-energy density obtained from the regularised product of the leading eigenvalues of the nearly zero modes. As we illustrate in Appendix \ref{app:Pit}, corrections which are subleading at fixed Matsubara number can, in principle, modify the logarithmic temperature dependence after summing over the entire tower. Even at fixed $n$, extending the result to the full diffusive branches requires control of the momentum region $\omega_n\ll Dk^2\ll Dk_m^2$ which contributes to the logarithm. It would also be interesting to determine whether the remaining spectrum or the Jacobian in \eqref{eq:specif_F} contributes at the same order.

Our results also raise questions regarding quantum corrections to the transport coefficients of near-extremal black branes. In particular, quantum corrections to the shear viscosity have recently been studied in \cite{Nian:2025oei, PandoZayas:2025snm, Cremonini:2025yqe, Gouteraux:2025exs, Kanargias:2025vul, Betzios:2026mjl} and, in the presence of momentum relaxation, in \cite{Das:2026ujn}. The coefficient of the Schwarzian action governing the spatially homogeneous fluctuations is proportional to the transverse volume $\mathcal{V}$ and, as a result, their quantum effects are suppressed in the infinite-volume limit at fixed nonzero temperature. As we saw in Section \ref{sec:One_loop_res}, the continuum of nearly zero modes carrying nonzero transverse momentum gives a finite contribution to the one-loop free-energy density in this limit. Even in the case of spatially homogeneous external sources, the internal propagators entering the one-loop corrections to the corresponding correlation functions can carry nonzero transverse momentum. This raises the question of whether the modes we have identified in this work give rise to quantum corrections to the shear viscosity which survive the thermodynamic limit.

Our construction of the outer profiles also allows us to estimate the contribution of the exterior to interactions between the nearly zero modes. Consider first a toroidal horizon of fixed size, as in Section~\ref{sec:near_extrem}, and restrict attention to spatially homogeneous modes at fixed Matsubara numbers. On a fixed radial interval $0<r_1\leq r\leq r_2$, the outer profile of a normalised mode is of order $T^{p_a}$, with $p_a=1$ for the translational and $U(1)$ modes and $p_a=2$ for the Schwarzian modes. Since the eigenvalues vanish linearly with $T$, the contribution of a single harmonic to the position-space propagator scales as
\begin{align*}
	G_a^{(n)}(r,r')\sim
	\frac{V^O_{a,n}(r)\otimes V^O_{a,-n}(r')}{\lambda_{a,n}}
	=\mathcal O\left(T^{2p_a-1}\right)\,,
\end{align*}
where we have suppressed the Fourier factors and temperature-independent normalisations. In particular, a translational or $U(1)$ propagator is of order $T$, while a Schwarzian propagator is of order $T^3$.

Rescaling the integration variables so that their Gaussian action is independent of temperature, the corresponding exterior fluctuations are of order $T^{1/2}$ and $T^{3/2}$, respectively. On the fixed radial interval, derivatives do not increase this estimate, while the integral over Euclidean time gives a factor of $1/T$. A local vertex involving $m$ such fluctuations, of which $s$ are Schwarzian modes, therefore contributes at most
\begin{align}
	\mathcal V^{\mathrm{ext}}_{m,s}
	=\mathcal O\left(T^{\frac{m}{2}+s-1}\right)\,.
\end{align}
For $m=2$ and $s=0$ this counting allows an unsuppressed contribution, consistently with the dependence of the leading eigenvalue shifts on the exterior matching data. All higher vertices are suppressed on this interval. In particular, consider a connected vacuum diagram with $I$ internal propagators of the above families, of which $I_S$ are Schwarzian, and $V$ interaction vertices in the same interval. At fixed Matsubara harmonics its contribution to $\log Z$ is at most of order $T^{I+2I_S-V}=T^{\ell-1+2I_S}$, where $\ell=I-V+1$ is the number of loops.

We expect the same counting to apply to other compact horizons whenever the nearly zero modes have the same temperature dependence in the exterior and their eigenvalues vanish linearly with $T$. It remains to determine how interactions in the throat and the matching region, diagrams involving other modes and the sums over Matsubara harmonics affect this estimate. In the planar limit one must also account for the integration over arbitrarily small transverse momenta.

Einstein–Maxwell–scalar branes offer a natural setting in which to test the relation between classical transport and the one-loop free energy, particularly when an irrelevant deformation of the $AdS_2$ throat has dimension $1<\Delta<3/2$. When this deformation is turned on, its backreaction can give a classical free-energy correction proportional to $T^{2\Delta-1}$, which dominates the usual Schwarzian $T^2$ term at low temperature \cite{Maldacena:2016upp}. Matching the coupled metric, gauge and scalar fluctuations in the throat to static perturbations of the full extremal brane with vanishing boundary sources would allow us to determine how the soft eigenvalues are lifted at small temperature and momentum. Do the diffusivities and the first Matsubara harmonic of each tower still suffice to determine the leading soft-mode contribution to the one-loop free energy?

\appendix
\section{Expressions for operators}\label{app:Quad_act}
We give the four blocks of the bulk operator $L$ appearing in the quadratic Einstein–Maxwell action \eqref{eq:I_tot}, before gauge fixing. All contractions and covariant derivatives use the background metric. The expressions hold off-shell and determine the quadratic bulk action up to a total divergence,
\begin{align}\label{eq:Lichn}
	L_{hh}^{\alpha \beta,\mu\nu}&=-\frac{1}{4}g^{\mu( \alpha}g^{\beta)\nu}\nabla^2+\frac{1}{8}g^{\alpha\beta}g^{\mu\nu}\nabla^2+\frac{1}{2}G^{\alpha\beta}_{\kappa \rho}\,G^{\mu\nu}_{\lambda \sigma}\,g^{\rho\sigma}\nabla^\kappa \nabla^\lambda+\frac{1}{2}R^{\mu(\alpha\beta)\nu}\nn
	&+\frac{1}{4}g^{\mu\nu}R^{\alpha\beta}+\frac{1}{4}g^{\alpha\beta}R^{\mu\nu}-\frac{1}{2}R^{(\mu(\alpha} g^{\beta)\nu)}\nn
	&+\left(g^{\mu(\alpha}g^{\beta)\nu}-\frac{1}{2}g^{\alpha\beta}g^{\mu\nu}\right)\frac{1}{4}\left(R-2\Lambda-F_{\rho\sigma}F^{\rho\sigma}\right)\nn
	&-F^{\mu(\alpha}F^{\beta)\nu}-2F^{\rho(\alpha}g^{\beta)(\nu}F^{\mu)}{}_\rho-\frac{1}{2}F^{\alpha\rho}F^{\beta}{}_\rho\, g^{\mu\nu}-\frac{1}{2}F^{\mu\rho}F^{\nu}{}_\rho\, g^{\alpha\beta}\,,\nn
	L_{AA}^{\mu\nu}&=-2(g^{\mu\nu}\nabla^2-R^{\mu\nu}-\nabla^\mu\nabla^\nu)\,,\nn
	L_{Ah}^{\beta,\mu\nu}&=-g^{\mu\nu}F^{\alpha\beta}\nabla_\alpha -4F^{(\mu[\alpha} g^{\beta]\nu)}\nabla_\alpha-g^{\mu\nu}\nabla_\alpha F^{\alpha\beta}-4\,\nabla_\alpha F^{(\mu[\alpha}g^{\beta]\nu)}\,,\nn
	L_{hA}^{\mu\nu,\beta}&=g^{\mu\nu}F^{\alpha\beta}\nabla_\alpha+4F^{(\mu[\alpha}g^{\beta]\nu)}\nabla_\alpha\,.
\end{align}

The quadratic action \eqref{eq:I_tot} is bilinear in the fluctuations, with no complex conjugation. Under integration by parts, the diagonal blocks $L_{hh}$ and $L_{AA}$ are formally symmetric, while the mixed blocks $L_{hA}$ and $L_{Ah}$ are formal transposes of one another. For arbitrary perturbations, these relations take the form,
\begin{align}
h_{1\alpha\beta}L^{\alpha\beta,\mu\nu}_{hh}h_{2\mu\nu}&=h_{2\alpha\beta}L^{\alpha\beta,\mu\nu}_{hh}h_{1\mu\nu}+t.d.\,,\nn
 \delta_1 A_\mu\,L_{AA}^{\mu\nu}\,\delta_2 A_\nu&=\delta_2 A_\mu\,L_{AA}^{\mu\nu}\,\delta_1 A_\nu+t.d.\,,\nn
 h_{\alpha\beta}L^{\alpha\beta,\mu}_{hA}\delta A_\mu &=\delta A_\alpha L_{Ah}^{\alpha,\mu\nu}h_{\mu\nu}+t.d.\,,
\end{align}
where $t.d.$ denotes a covariant total divergence. Upon integration, these divergences give the surface term $\mathcal{S}[V_1,V_2]$ in \eqref{eq:herm_cond} for $\Delta=\mathcal{G}^{-1}L$. Appendix~\ref{app:Surf} evaluates this term for the near-horizon modes.

The quadratic action fixes the formally symmetric bulk operator $L$ uniquely. To see this, let $K$ be the difference between two formally symmetric operators that give the same quadratic action up to a total divergence. Then $Q[u]\equiv\int d^dx\,\sqrt{g}\,u^T K u$ vanishes for every compactly supported perturbation $u$. For any two such perturbations $u$ and $v$, we therefore have
$$
\begin{aligned}
	0 &= Q[u+v]-Q[u]-Q[v] \\
	&= \int d^dx\,\sqrt{g}\,\bigl(u^T K v+v^T K u\bigr) \\
	&= 2\int d^dx\,\sqrt{g}\,u^T K v\,,
\end{aligned}
$$
where the last equality follows from the formal symmetry of $K$. Since $u$ is arbitrary, $Kv=0$ for every compactly supported $v$, and hence $K=0$ as a bulk differential operator. The assumption of formal symmetry is essential. For a scalar field in one dimension, adding the formally antisymmetric operator $2\partial_\tau$ changes the quadratic density by the total derivative $2\phi\,\partial_\tau\phi=\partial_\tau(\phi^2)$. Boundary terms in the variational problem must still be specified separately.

\section{Evaluation of surface terms}\label{app:Surf}
In this appendix, we present more details regarding the computation of the surface terms appearing in \eqref{eq:eig_eq} for all three types of zero modes.

For the translational mode, in the inner region we have
\begin{align}
\delta (ds^2)=e^{i n \tau}\left(2\,h^I_{\tau x}(Y)\,d\tau\, dx+2\,h^I_{Y x}(Y)\,dY\, dx\right)\,,\quad \delta A=e^{i n \tau}\delta a^I_x(Y)\,dx\,.
\end{align}
The radial functions are expanded in $T$ as,
\begin{align}\label{eq:tr_inn_exp}
h^I_{\tau x}=h^I_{\tau x(0)}+T\,h^I_{\tau x(1)}+\cdots\,,\quad
h^I_{Y x}=h^I_{Y x(0)}+T\,h^I_{Y x(1)}+\cdots\,,\quad
\delta a^I_{x}=T\, \delta a^I_{x(1)}+\cdots
\end{align}
where the leading part, $h^I_{\tau x(0)},\,h^I_{Y x(0)}$, is given in \eqref{eq:Transl_mode} with $c^i=\delta^i_x$. Evaluating the surface term appearing in \eqref{eq:eig_eq} we find
\begin{align}
    \mathcal{S}_{tr.}=\frac{n}{L^2}\left[\left(\frac{Y-1}{Y+1}\right)^\frac{n}{2}\left(3\,n\,h^I_{Y x(1)}+3i\,{h_{\tau x(1)}^{I\prime}}+2\sqrt{3}L\,\delta a^I_{x(1)}\right)\right]^{Y\to\infty}_{Y\to 1}.
\end{align}
Due to the regular expansions near the horizon, the surface term at $Y\to1$ vanishes,\footnote{This is automatic for $n>1$. For $n=1$ a constant term naively survives from the horizon. However, taking the $x$ component gauge fixing condition \eqref{eq:gauge_cond} at order $T$, and expanding it near $Y=1$ we find that the specific combination of terms that appears in the $Y\to1$ surface term indeed vanishes.} and all the contribution will come from $Y\to \infty$. The asymptotics of the subleading components in this region have to be matched to the outer solution.  

Let us suppose that at large $Y$,
\begin{align}\label{eq:L_Y}
    h^I_{\tau x(1)}=\frac{\alpha_{\tau x}}{Y^{\beta_{\tau x}}}+\cdots\,,\quad h^I_{Y x(1)}=\frac{\alpha_{Y x}}{Y^{\beta_{Y x}}}+\cdots,\quad\delta a^I_{ x(1)}=\frac{\alpha_{ x}}{Y^{\beta_{ x}}}+\cdots\,.
\end{align}
Then, changing to the outer variables $\hat{\tau},\, r$, these terms will contribute as,
\begin{align}\label{eq:subl_match_tr}
    &h^I_{\hat{\tau} x}=2\pi\left(\frac{\pi L^2}{3}\right)^{\beta_{\tau x}}\,\frac{T^{2+\beta_{\tau x}}\,\alpha_{\tau x}}{r^{\beta_{\tau x}}},\quad
    h^I_{rx}=\left(\frac{\pi L^2}{3}\right)^{\beta_{Y x}-1}\,\frac{T^{\beta_{Y x}}\,\alpha_{Y x}}{r^{\beta_{Y x}}}\,,\nn
    &\delta a^I_{ x}=\left(\frac{\pi L^2}{3}\right)^{\beta_{x}}\,\frac{T^{\beta_{ x}+1}\,\alpha_{ x}}{r^{\beta_{ x}}}\,.
\end{align}
These terms will have to match to the $r\to 0$ asymptotics of the outer mode \eqref{eq:Outer_tr}. According to our discussion in section \ref{subsec:zero_out}, we know that all the components of the outer mode start at order $T$. Consistency with the temperature exponents appearing in \eqref{eq:subl_match_tr} constrains the $\beta$'s as follows
\begin{align}
  \beta_{\tau x}\geq-1,\quad \beta_{Yx}\geq1,\quad\beta_x\geq0\,. 
\end{align}
Taking the $\beta$'s to saturate the bounds, we will have to match \eqref{eq:subl_match_tr} to the asymptotics of the leading outer solution, \eqref{eq:out_tran_rx}, \eqref{eq:out_transl_lead}, which has near $r\to0$,
\begin{align}\label{eq:outer_asymp}
    h_{rx}^O&=T\left(\frac{\,c_{rx}}{6\,r_0^2\,r^2}-\frac{c_{rx}}{9\,r_0^3\,r}+\mathcal{O}(r^0)\right)\,,\quad
    h_{\hat{\tau}x}^O=T\left(-\frac{r_0^2\, v_\tau}{L^2}-\frac{2\,r_0\,v_\tau}{L^2}r+\mathcal{O}(r^2)\right)\,,\nn
    \delta a_x^O&=T\left(\frac{i\sqrt{3}\,r_0\,v_\tau}{L}-\frac{i\sqrt{3}\,v_\tau}{L}r+\mathcal{O}(r^2)\right)\,.
\end{align}
Matching the leading terms of the two metric components to the inner solution gives \eqref{eq:tr_M_1} and \eqref{eq:tr_M_2}. The $1/r$ term in $h^O_{rx}$ and the linear term in $h^O_{\hat\tau x}$ of \eqref{eq:outer_asymp} fix $\alpha_{Yx}$ and $\alpha_{\tau x}$ in \eqref{eq:subl_match_tr}, respectively. Since the leading inner mode has vanishing gauge field, the constant term in $\delta a_x^O$ fixes $\alpha_x$,
\begin{align}
    \alpha_{Yx}=-\frac{2\,L^2n\,\pi}{9r_0},\quad \alpha_{\tau x}=\frac{2\,i L^2 n\,\pi}{3\,r_0},\quad \alpha_x=\frac{2\sqrt{3}L\, n\,\pi}{r_0}\,.
\end{align}
From \eqref{eq:L_Y}, the surface contribution is
\begin{align}
    \mathcal{S}_{tr.}=\frac{n}{L^2}\left(3i\,\alpha_{\tau x}+2\sqrt{3}L\, \alpha_x\right)=\frac{10\,n^2\pi}{r_0}\,.
\end{align}

The $U(1)$ and Schwarzian modes in the inner region are both described by the ansatz,
\begin{align}
    \delta (ds^2)&=e^{i n \tau}\left(h^I_{\tau\tau}(Y)d\tau^2+2h^I_{\tau Y}(Y)d\tau dY+h_{YY}^I(Y)dY^2+h_{xx}^I(Y)(dx^2+dy^2)\right)\,,\nn
    \delta A&=e^{i n \tau}\left(\delta a^I_{\tau}(Y)d\tau+\delta a^I_Y(Y)dY\right)\,.
\end{align}
All functions have a $T$ expansion as in \eqref{eq:tr_inn_exp}. The Schwarzian has zero gauge field and $h_{xx}^I$ at zeroth order, while the $U(1)$ has only the latter component zero.

For the Schwarzian modes, the surface term is
\begin{align}
    \mathcal{S}_{Sch}=-\frac{3}{L^2}\left[\left(\frac{Y-1}{Y+1}\right)^\frac{n}{2}\left(h^{I\prime}_{x x(1)}+\frac{n}{Y^2-1}h^I_{xx(1)}\right)\right]^{Y\to\infty}_{Y\to 1}\,.
\end{align}
Their asymptotic matching requires that the outer solution begins at order $T^2$, as mentioned in the main text. Then, it follows that at large $Y$,
\begin{align}\label{eq:Large_Y_Sch}
    &h^I_{\tau \tau(1)}=\alpha_{\tau\tau}\,Y+\cdots,\quad  h^I_{\tau Y(1)}=\frac{\alpha_{\tau Y}}{Y}+\cdots,\quad h^I_{YY(1)}=\frac{\alpha_{YY}}{Y^3}+\cdots,\nn
    &h^I_{xx(1)}=\frac{\alpha_{xx}}{Y}+\cdots,\quad\delta a^I_{\tau(1)}=\alpha_\tau+\cdots,\quad\delta a^I_{Y(1)}=\frac{\alpha_Y}{Y^2}+\cdots\,.
\end{align}
Using the above asymptotics and the corresponding expansions near the horizon, we find $\mathcal{S}_{Sch}=0$, thus, the explicit expressions of the coefficients appearing in \eqref{eq:Large_Y_Sch} are not needed in this case.

The surface term for the $U(1)$ modes is
\begin{align}
	\mathcal S_{U(1)}&=\frac{2n}{L^5(7n-6)}
	\left[\left(\frac{Y-1}{Y+1}\right)^{n/2}
	\left\{24\sqrt{3}r_0^2\left((Y^2-1)h^I_{YY(1)}
	+\frac{h^I_{\tau\tau(1)}}{Y^2-1}\right)\right.\right.\nn
	&\quad{}-48Lr_0^2\left(n\delta a^I_{Y(1)}
	+i\delta a^{I\prime}_{\tau(1)}\right)\nn
	&\quad\left.\left.{}+\sqrt{3}L^4\left(
	\frac{7+n^2-nY-7Y^2}{Y^2-1}h^I_{xx(1)}
	+(n-Y)h^{I\prime}_{xx(1)}\right)\right\}\right]_{Y\to1}^{Y\to\infty}\,.
\end{align}
The contribution from $Y\to1$ is again zero,\footnote{For $n>1$ the horizon term vanishes by regularity. At $n=1$ the $xx$ eigenvalue equation at order $T$ cancels the possible constant term.}  and the nontrivial contribution comes solely from the matching region. The asymptotic matching requires that the outer solution starts at order $T$. Then, at $Y\to\infty$ the components can be larger by a factor of $Y$, compared to the Schwarzian, namely,
\begin{align}\label{eq:Large_Y_U1}
    &h^I_{\tau \tau(1)}=\tilde{\alpha}_{\tau\tau}\,Y^2+\cdots,\quad  h^I_{\tau Y(1)}=\tilde{\alpha}_{\tau Y}+\cdots,\quad h^I_{YY(1)}=\frac{\tilde{\alpha}_{YY}}{Y^2}+\cdots,\nn
    &h^I_{xx(1)}=\tilde{\alpha}_{xx}+\cdots,\quad\delta a^I_{\tau(1)}=\tilde{\alpha}_\tau\, Y+\cdots,\quad\delta a^I_{Y(1)}=\frac{\tilde{\alpha}_Y}{Y}+\cdots\,.
\end{align}
We determine the coefficients in \eqref{eq:Large_Y_U1} by expanding the outer solution at small $r$ and matching in the overlap region. For example, the constant term $\tilde{\alpha}_{xx}$ in $h^I_{xx(1)}$ matches $h^O_{xx(0)}(0)$, since both enter the fluctuation at order $T$. In the shifted radial coordinate, $g_{xx}=(r+r_+)^2/L^2$, so the temperature variation at fixed $\mu$ and the compensating radial diffeomorphism give
$$
\tilde{\alpha}_{xx}
= h^O_{xx(0)}(0)
= \frac{2r_0}{L^2}\left(\frac{2\pi L^2}{3}\,\delta T+\xi^r_{\rm aux}(0)\right)
= \frac{4\pi r_0}{7}\,\delta T\,.
$$
Using the $U(1)$ matching data at the end of Section~\ref{subsec:zero_out} and expressing the remaining components in the inner coordinates, we obtain,
\begin{align}
&\tilde{\alpha}_{\tau\tau}=\frac{32 L^3 n\,\pi}{21\sqrt{3}\,r_0(7n-6)},\quad\tilde{\alpha}_{\tau Y}=-\frac{10i\,L^3\,n\pi}{9\sqrt{3}r_0(7n-6)},\quad\tilde{\alpha}_{YY}=\frac{4\,L^3 n\,\pi}{9\sqrt{3}\, r_0(7n-6)},\nn &\tilde{\alpha}_{xx}=\frac{8\sqrt{3}\,n\,\pi\,r_0}{L(7n-6)}\,\quad \tilde{\alpha}_{\tau}=-\frac{16\,i\, L^2 n\,\pi}{21\,r_0(7n-6)},\quad\tilde{\alpha}_{Y}=-\frac{16 L^2 n\pi}{9\, r_0(7n-6)}\,.
\end{align}
The surface contribution for the $U(1)$ modes is then,
\begin{align}
    \mathcal{S}_{U(1)}=\frac{2n}{L^5(7n-6)}\left(24\sqrt{3}\,r_0^2\,( \tilde{\alpha}_{\tau\tau}+\tilde{\alpha}_{YY})-48i\,L\,r_0^2\tilde{\alpha}_\tau-7\sqrt{3}\, L^4\tilde{\alpha}_{xx}\right)=-\frac{944\, n^2 \pi\, r_0}{3\,L^2\,(7n-6)^2}\,.
\end{align}

\section{Quadratic action for the nearly zero modes}\label{app:homogeneous}

\subsection{Homogeneous modes}\label{app:soft_homogeneous}

We consider the homogeneous modes on a torus of fixed volume $\mathcal V$.
For an eigenmode of $\Delta$ we have $I_{(2)}[V]=\lambda\langle V,V\rangle$.
At fixed Matsubara number, the norm of the nearly zero modes becomes increasingly localised in the throat as we approach extremality.
Consequently, to leading order in $T$, we can evaluate the norm using only the zero modes of the extremal throat.
The eigenvalues, on the other hand, can retain information about the exterior geometry through the surface terms discussed in Section \ref{sec:near_extrem}.

Let $(X,\Lambda)$ generate one of the zero modes of Section~\ref{subsec:Zero_inner} and write,
\begin{align}
	h_{\mu\nu}=2\nabla_{(\mu}X_{\nu)}\,,\qquad
	\delta A_\mu=\partial_\mu\Psi+X^\nu F_{(0)\nu\mu}\,,\qquad
	\Psi=\Lambda+X^\nu A_{(0)\nu}\,.
\end{align}
Substituting in \eqref{eq:bilin_def}, integrating by parts and using the gauge conditions \eqref{eq:gauge_cond}, we find
\begin{align}\label{eq:hom_norm}
	\langle V,V\rangle=\mathcal{V}\int_0^{2\pi}d\tau\,
	\left[\sqrt{g_{(0)}}\left(2X_\nu\tilde h^{Y\nu}+\Psi\,\delta A^Y\right)\right]_{Y=1}^{Y\to\infty}\,.
\end{align}
Regularity at $Y=1$ leaves only the contribution from the boundary of $AdS_2$.
In particular, evaluating \eqref{eq:hom_norm} only requires the leading inner mode.
We denote the reparametrisation of the Euclidean time, the displacements along the torus and the $U(1)$ phase by
\begin{align}
	\epsilon=\lim_{Y\to\infty}\frac{X^\tau}{2\pi T}\,,\qquad
	u^i=\lim_{Y\to\infty}X^i\,,\qquad
	\phi=\lim_{Y\to\infty}\frac{\Lambda}{L}\,,
\end{align}
respectively.
The factors of $2\pi T$ and $L$ follow from $\tau=2\pi T\hat\tau$ and our normalisation of the chemical potential, $A_{\hat\tau}\to-iL\mu$ at the $AdS_4$ boundary.
We consider a single cosine, with the same result for a sine.

\paragraph{Schwarzian modes.}
Consider the metric perturbation $a_n\,{\rm Im}\,h^{(n)}_{ab}$ in \eqref{eq:Sch_mode}, generated by $X=a_n\,{\rm Im}\,\xi_{(n)}$ and $\Lambda=-ia_n\,{\rm Re}\,\chi_{(n)}$.
From \eqref{eq:Sch_diffeo} we obtain, for $n\geq 2$,
\begin{align}
	\epsilon(\hat\tau)=\epsilon_n\cos(\omega_n\hat\tau)\,,\qquad
	\epsilon_n=\frac{3a_n}{2\pi T L^2 n(n^2-1)}\,.
\end{align}
Only the term proportional to $X_\tau\tilde h^{Y\tau}$ contributes to \eqref{eq:hom_norm}.
Using \eqref{eq:Sch_eig} we then find, to leading order,
\begin{align}
	\langle V_{Sch.},V_{Sch.}\rangle
	&=\frac{6\pi\mathcal{V} r_0^2 a_n^2}{L^4 n(n^2-1)}\,,\nn
	I_{(2)}[\epsilon]
	&=\frac{8\pi^4}{3}\mathcal{V}r_0 T^3 n^2(n^2-1)\epsilon_n^2\,.
\end{align}
Notice also that the compensating gauge transformation of the Schwarzian mode satisfies
\begin{align}\label{eq:hom_shift}
	\lim_{Y\to\infty}\frac{\chi_{(n)}}{L}
	=-\frac{i}{2\sqrt{3}}\lim_{Y\to\infty}\xi^\tau_{(n)}\,.
\end{align}
It follows that the combination $\Phi=\phi+i\pi T\epsilon/\sqrt{3}$ vanishes for a Schwarzian mode.

\paragraph{Translational modes.}
For a displacement $u(\hat\tau)=u_n\cos(\omega_n\hat\tau)$ along $x$, \eqref{eq:xi_transl} gives $u_n=L^2 c^x_{(n)}/r_0^2$ for real $c^x_{(n)}$.
Restoring the overall factor of $T$ in the outer solution, we see from \eqref{eq:tr_M_2} that the Euclidean boost is fixed by the time derivative of the displacement.
From \eqref{eq:hom_norm} and \eqref{eq:eig_Tr_U1} we obtain
\begin{align}\label{eq:hom_tr_norm}
	\langle V_{tr.},V_{tr.}\rangle
	=2\pi n\mathcal{V}\,\frac{r_0^4}{L^4}u_n^2\,,\qquad
	I_{(2)}[u]=12\pi^2 n^2 T\mathcal{V}\,\frac{r_0^3}{L^4}u_n^2\,.
\end{align}

\paragraph{$U(1)$ modes.}
Although the Schwarzian mode has $\delta A=0$, its compensating gauge transformation contributes to the phase of the linear combination \eqref{eq:Gauge_mode}.
Setting $D_n=7n-6$ and $b_n=2Ln(n+1)/(\sqrt{3}D_n)$, we have
\begin{align}
	X_{(n)}=G_{(n)}-b_n\xi_{(n)}\,,\qquad
	\widetilde\Lambda_{(n)}=\Lambda_{(n)}-b_n\chi_{(n)}\,.
\end{align}
Substituting the expressions of Section~\ref{subsec:Zero_inner} gives
\begin{align}
	X^Y_{(n)}=-\frac{2\sqrt{3}n}{LD_n}\Theta_{(n)}\,,\qquad
	X^\tau_{(n)}=\frac{i}{n}\partial_Y X^Y_{(n)}\,,\qquad
	\widetilde\Lambda_{(n)}=\frac{1}{D_n}\left(7+\frac{n}{Y+1}\right)\Theta_{(n)}\,.
\end{align}
The factors of $n-1$ have cancelled and the result holds also for $n=1$.
Using \eqref{eq:bgr_extr} we find
\begin{align}
	\Psi_{(n)}=\widetilde\Lambda_{(n)}+X^\tau_{(n)}A_{(0)\tau}
	=\frac{7}{D_n}\Theta_{(n)}\,,\qquad
	\delta A_{(n)}=\frac{8}{D_n}d\Theta_{(n)}\,.
\end{align}
The extra contribution to $\delta A_{(n)}$ comes from the term $X^\nu F_{(0)\nu\mu}$.
Denoting by $V$ the positive frequency mode of \eqref{eq:Gauge_mode}, we have $(V,V)_C<0$.
Following Section~\ref{sec:one_loop_gen}, we thus take $V_\Phi=\alpha_n(V-CV^\ast)/2$ with $\alpha_n$ real.
This gives a real gauge field perturbation and an imaginary metric perturbation.
Since $X^\tau_{(n)}$ vanishes at large $Y$, we have $\Phi=\phi=\Phi_n\cos(\omega_n\hat\tau)$ with $\Phi_n=7\alpha_n/(LD_n)$.
Only the Maxwell term contributes at the upper limit of \eqref{eq:hom_norm}, giving
\begin{align}\label{eq:hom_phase_norm}
	\langle V_\Phi,V_\Phi\rangle
	=\frac{8\pi n}{7}\mathcal{V}r_0^2\Phi_n^2\,,\qquad
	I_{(2)}[\Phi]=8\pi^2 n^2 T\mathcal{V}r_0\Phi_n^2\,.
\end{align}

\paragraph{Thermodynamic coefficients.}
Combining the three families and denoting derivatives with respect to $\hat\tau$ by a dot, we find for the nonzero harmonics,
\begin{align}\label{eq:hom_action}
	\frac{I_{(2)}}{\mathcal V}
	&=\int_0^{1/T}d\hat\tau\,\left\{
	\frac{\gamma_\varrho}{8\pi^2}\left[\ddot\epsilon^2-(2\pi T)^2\dot\epsilon^2\right]
	+\frac{\chi_{\varrho\varrho}}{2}\left(\dot\phi+iT\frac{ds_0}{d\varrho_0}\dot\epsilon\right)^2
	+\frac{\chi_{\Pi\Pi}}{2}\delta_{ij}\dot u^i\dot u^j\right\}\,.
\end{align}
Notice that, with our choice of contour, the independent real variables are $\epsilon$, $\Phi$ and $u^i$, so that $\phi$ is in general complex.
From the classical thermodynamics of Section~\ref{sec:Background} we have
\begin{align}
	\gamma_\varrho&=\left.\left(\frac{\partial s}{\partial T}\right)_\varrho\right|_{T=0}
	=\frac{8\pi^2r_0}{3}\,,\qquad
	\frac{ds_0}{d\varrho_0}=\frac{\pi}{\sqrt{3}}\,,\nn
	\chi_{\varrho\varrho}&=\left.\left(\frac{\partial\varrho}{\partial\mu}\right)_T\right|_{T=0}
	=8r_0\,,\qquad
	\chi_{\Pi\Pi}=\left.(\varepsilon+p)\right|_{T=0}=\frac{12r_0^3}{L^4}\,,
\end{align}
where $s_0$ and $\varrho_0$ are the extremal entropy and charge densities.
In obtaining $\gamma_\varrho$ we used $r_+=r_0+\pi L^2 T/3+\mathcal{O}(T^2)$ at fixed $Q$.
The momentum susceptibility follows by boosting the equilibrium stress tensor, with $\varepsilon=2M/L^4$ and $p=-w=M/L^4$.

The first two terms in \eqref{eq:hom_action} agree with the action of \cite{Sachdev:2019bjn} expanded to quadratic order in $\epsilon$ and $\phi$, with $f(\hat\tau)=\hat\tau+\epsilon(\hat\tau)$ and the opposite sign for the phase in our conventions.
In particular, the change of variables from $\phi$ to $\Phi$ which diagonalises the quadratic action follows from the compensating gauge transformation \eqref{eq:hom_shift}.
Although we work in the grand canonical ensemble, the coefficient of the Schwarzian involves the specific heat at fixed charge density.
At fixed chemical potential the charge density also varies with temperature, giving
\begin{align}
	\gamma_\mu=\left.\left(\frac{\partial s}{\partial T}\right)_\mu\right|_{T=0}
	=\gamma_\varrho+\chi_{\varrho\varrho}\left(\frac{ds_0}{d\varrho_0}\right)^2
	=\frac{16\pi^2 r_0}{3}\,,
\end{align}
in agreement with \eqref{eq:thermo_densities}.

The translational contribution to \eqref{eq:hom_action} is the analogue of the rotational contribution to the effective action of near-extremal black holes with spherical horizons discussed in \cite{Iliesiu:2020qvm}, with the angular momentum susceptibility replaced by the momentum susceptibility of the black brane.
The relation between the thermodynamic susceptibilities and the action of the nearly zero modes, as well as the importance of matching to the exterior geometry, was also discussed in \cite{Kolanowski:2024zrq}.

\subsection{Modes at nonzero momentum}\label{app:soft_finite_k}

We would now like to determine the leading corrections to \eqref{eq:hom_action} at small momentum.
To this end we take the planar limit, keeping $\mathcal V$ as a volume regulator.
At fixed $n$, the shifts in the eigenvalues found in Section~\ref{sec:near_extrem} are linear in $T$.
For the Schwarzian and transverse translational modes the leading momentum correction is proportional to $k^2$, while the $U(1)$ and longitudinal translational modes mix already at order $k$.
As in Section~\ref{subsec:T_k_corr}, we thus keep $k^2/T$ fixed in the first case and $k/T$ fixed in the second.

For a wave vector along $x$, we denote the amplitudes of the displacements along $x$ and $y$ by $u_{\parallel,n}$ and $u_{\perp,n}$, respectively.
We consider a single cosine of $\omega_n\hat\tau+kx$, with $\omega_n=2\pi nT>0$, and obtain the same result for a sine.
We will again make use of the combination
\begin{align}
	\Phi=\phi+iT\frac{ds_0}{d\varrho_0}\epsilon\,.
\end{align}
At nonzero momentum, $\epsilon$, $\Phi$ and $u^i$ parametrise the leading inner profiles of Section~\ref{subsec:Finite_k}.
Notice that we have multiplied the fluctuations by the plane wave $e^{ikx}$.
A spatially dependent diffeomorphism acting on the background would have generated additional terms involving derivatives of the plane wave.

\paragraph{Schwarzian and transverse translational modes.}
As in Appendix~\ref{app:soft_homogeneous}, to leading order we can evaluate the norm in the throat.
For both families the plane waves cancel between opposite Fourier harmonics and the norm is thus the same as for the homogeneous modes.
We can therefore obtain the quadratic action by multiplying the homogeneous result by $\lambda(n,k)/\lambda(n,0)$.
From \eqref{eq:dr_S} and \eqref{eq:dr_Tr} this ratio is $1+Dk^2/\omega_n$, with $D=D_\varepsilon$ and $D=D_\Pi$, respectively.
We thus obtain
\begin{align}
	\frac{I_{(2)}[\epsilon]}{\mathcal V}
	&=\frac{\gamma_\varrho}{16\pi^2 T}\,\omega_n
	\big(\omega_n+D_\varepsilon k^2\big)
	\big(\omega_n^2-4\pi^2 T^2\big)\epsilon_n^2\,,\quad n\geq 2\,,
	\label{eq:soft_action_S}\\
	\frac{I_{(2)}[u_\perp]}{\mathcal V}
	&=\frac{\chi_{\Pi\Pi}}{4T}\,\omega_n
	\big(\omega_n+D_\Pi k^2\big)u_{\perp,n}^2\,,\quad n\geq 1\,.
	\label{eq:soft_action_T}
\end{align}
The expressions for both signs of $n$ follow by replacing $\omega_n$ by $|\omega_n|$ in the two kernels.
Notice that the term proportional to $k^2$ in \eqref{eq:soft_action_S} has the same frequency dependence as the spatial coupling of the reparametrisations in the SYK lattice \cite{Gu:2016oyy,Davison:2016ngz}.
In the transverse sector we recognise the zero temperature shear viscosity \cite{Moitra:2020dal} in the combination
\begin{align}
	\chi_{\Pi\Pi}D_\Pi=\frac{r_0^2}{L^2}=\frac{s_0}{4\pi}=\eta_0\,.
\end{align}

\paragraph{Coupled longitudinal modes.}
As we saw in Section~\ref{subsec:T_k_corr}, for $k\sim T$ the $U(1)$ and longitudinal translational modes mix at leading order.
It is convenient in this case to compute the quadratic action before diagonalising the two modes.
Denoting by $U=V_{U(1)}$ and $B=V_{tr.\parallel}$ the positive frequency modes of \eqref{eq:long_mixing}, we take
\begin{align}\label{eq:soft_coupled_basis}
	V=\frac{LD_n}{7}\Phi_n\,\frac{U-CU^\ast}{2}
	+\frac{r_0^2}{L^2}u_{\parallel,n}\,\frac{B+CB^\ast}{2}\,,\qquad D_n=7n-6\,.
\end{align}
Here $\Phi_n$ and $u_{\parallel,n}$ are real and the relative sign between $U$ and $CU^\ast$ follows from the choice of contour for the $U(1)$ mode in Appendix~\ref{app:soft_homogeneous}.

Let us now return to the two coupled equations in Section~\ref{subsec:T_k_corr} from which we obtained \eqref{eq:coupled_sol}.
Writing the matrix appearing in these equations as $K_n-\lambda_{(1)}H_n$, we have
\begin{align*}
	(K_n-\lambda_{(1)}H_n)
	\begin{pmatrix}\alpha_{U(1)}\\ \alpha_{tr.\parallel}\end{pmatrix}=0\,,\qquad
	H_n=\begin{pmatrix}
		-\dfrac{56n r_0^2}{L^2D_n^2}&0\\[3pt]
		0&2n
	\end{pmatrix}.
\end{align*}
As can be seen from \eqref{eq:eig_coupled}, $H_n$ is the matrix of the Hermitian form $(\, ,\,)_C$ on the two zero modes, with the overall factor of $2\pi\mathcal V$ suppressed.
The matrix $K_n$ includes the surface terms \eqref{eq:s_terms} which arise from matching to the exterior.

Writing $z=(\Phi_n,u_{\parallel,n})^{\rm T}$ and comparing the positive frequency part of \eqref{eq:soft_coupled_basis} with \eqref{eq:VI0}, we find
\begin{align*}
	\begin{pmatrix}\alpha_{U(1)}\\ \alpha_{tr.\parallel}\end{pmatrix}
	=\frac{1}{2}R_n z\,,\qquad
	R_n=\begin{pmatrix}LD_n/7&0\\0&r_0^2/L^2\end{pmatrix}.
\end{align*}
To evaluate $\langle V,V\rangle$ we also need the coefficients of $CU^\ast$ and $CB^\ast$ in \eqref{eq:soft_coupled_basis}.
These are the components of $J R_n z/2$, where $J=\operatorname{diag}(-1,1)$.
Only terms pairing opposite Fourier harmonics contribute to the bilinear form and we thus find, to leading order,
\begin{align}\label{eq:soft_coupled_metric}
	\frac{\langle V,V\rangle}{\mathcal V}=z^{\rm T}G_n z\,,\qquad
	G_n=\pi R_n^{\rm T}JH_nR_n
	=\begin{pmatrix}
		8\pi n r_0^2/7&0\\
		0&2\pi n r_0^4/L^4
	\end{pmatrix}.
\end{align}
The diagonal elements of $G_n$ are precisely the coefficients of $\Phi_n^2$ and $u_n^2$ in the homogeneous norms per unit volume in \eqref{eq:hom_phase_norm} and \eqref{eq:hom_tr_norm}, respectively.
The two possible pairings give equal contributions, each with a factor of $1/4$ from \eqref{eq:soft_coupled_basis} and a factor of $2\pi$ from the integral over $\tau$.
The minus sign in $J$ compensates for the negative norm of the $U(1)$ mode in $H_n$.
Indeed, the rotation of the contour amounts to multiplying this mode by $i$, which reverses the sign of its contribution to $\langle V,V\rangle$ while leaving its Hermitian norm unchanged.

Let us now express the projection of the eigenvalue equation $\Delta V=\lambda V$ onto the two modes in terms of $z$.
Multiplying the coupled equations from the left by $R_n^{-1}H_n^{-1}$ and recalling that $\lambda=T\lambda_{(1)}+\mathcal{O}(T^2)$, we obtain to leading order
\begin{align}\label{eq:soft_coupled_projection}
	M_n z=\lambda z\,,\qquad M_n=T R_n^{-1}H_n^{-1}K_n R_n\,.
\end{align}
In solving the eigenvalue problem we allow the components of $z$ to be complex.
Using the surface terms in \eqref{eq:s_terms} and recalling that $k=qT$, we find
\begin{align*}
	T H_n^{-1}K_n=
	\begin{pmatrix}
		7n\pi T/r_0&-i\sqrt{3}LD_n k/(4r_0^2)\\
		-7i\sqrt{3}k/(LD_n)&6n\pi T/r_0
	\end{pmatrix}.
\end{align*}
The diagonal elements are precisely the homogeneous eigenvalues \eqref{eq:eig_Tr_U1}, while the off-diagonal elements are the terms linear in $k$ in \eqref{eq:long_mixing}.
For $k\sim T$ the diagonal terms proportional to $k^2$ in \eqref{eq:long_mixing} are of order $T^2$.
The correction of order $k$ to the bilinear form due to the Maxwell component of $B$ also contributes to the action at order $T^2$, since it multiplies an operator of order $T$.

Notice that the diagonal elements of $T H_n^{-1}K_n$ are real, while the off-diagonal ones are purely imaginary.
It then follows from $\Delta(CV^\ast)=C(\Delta V)^\ast$ that the same matrix acts on the combinations $(U-CU^\ast)/2$ and $(B+CB^\ast)/2$ in \eqref{eq:soft_coupled_basis}.
Changing to the normalisations of \eqref{eq:soft_coupled_basis}, we thus obtain
\begin{align}\label{eq:soft_coupled_M}
	M_n&=\begin{pmatrix}
		7\omega_n/(2r_0)&-7i\sqrt{3}k/(4L^2)\\
		-i\sqrt{3}L^2 k/r_0^2&3\omega_n/r_0
	\end{pmatrix},\qquad
	\frac{I_{(2)}[\Phi,u_\parallel]}{\mathcal V}
	=z^{\rm T}G_nM_n z\,.
\end{align}
Combining \eqref{eq:soft_coupled_metric} and \eqref{eq:soft_coupled_projection} gives
\begin{align*}
	G_nM_n=\pi T R_n^{\rm T}J K_n R_n\,.
\end{align*}
The off-diagonal elements of $K_n$ are equal and opposite, so that $J K_n$ and hence $G_nM_n$ are symmetric.
In particular, both off-diagonal elements of $G_nM_n$ are equal to $-i\varrho_0\omega_n k/(4T)$, where $\varrho_0=4\sqrt{3}r_0^2/L^2$ is the extremal charge density.
In terms of the charge and momentum susceptibilities we thus find, for $n\geq1$,
\begin{align}\label{eq:soft_action_L}
	\frac{I_{(2)}[\Phi,u_\parallel]}{\mathcal V}
	=\frac{1}{4T}\left[
	\chi_{\varrho\varrho}\omega_n^2\Phi_n^2
	+\chi_{\Pi\Pi}\omega_n^2 u_{\parallel,n}^2
	-2i\varrho_0\omega_n k\,\Phi_n u_{\parallel,n}\right].
\end{align}
For real $\Phi_n$ and $u_{\parallel,n}$ the real part of the quadratic form is positive definite.
Notice also that the mixed term is invariant under $(\omega_n,k)\to(-\omega_n,-k)$.

\paragraph{Spatial derivatives.}
Let us now return to position space.
The terms independent of $k$ in \eqref{eq:soft_action_S}, \eqref{eq:soft_action_T} and \eqref{eq:soft_action_L} reproduce \eqref{eq:hom_action}, with the factor of $\mathcal V$ replaced by an integral over the plane.
Denoting the transverse and longitudinal parts of the displacement by $\mathbf u_\perp$ and $\mathbf u_\parallel$, respectively, we can write the remaining terms as
\begin{align*}
	I_{(2)}^{\rm grad}
	&=\int_0^{1/T}\!d\hat\tau\int\!d^2x\,\bigg\{
	\frac{\gamma_\varrho D_\varepsilon}{8\pi^2}\,
	\partial_i\epsilon\,|\partial_{\hat\tau}|
	\left(-\partial_{\hat\tau}^2-4\pi^2T^2\right)\partial_i\epsilon\\
	&\hspace{35mm}
	+\frac{\eta_0}{2}\,\partial_i u_\perp^j\,|\partial_{\hat\tau}|\,\partial_i u_\perp^j
	-i\varrho_0\,\partial_i\Phi\,\dot u^i\bigg\}\,.
\end{align*}
Here $|\partial_{\hat\tau}|\equiv\sqrt{-\partial_{\hat\tau}^2}$ acts on the $n$-th harmonic by multiplication by $|\omega_n|$.
The first two terms, obtained for $k^2\sim T$, are thus nonlocal in Euclidean time.
Under the formal retarded continuation of Section~\ref{subsec:hydro}, the factors of $|\omega_n|$ multiplying $k^2$ in \eqref{eq:soft_action_S} and \eqref{eq:soft_action_T} give rise to the dissipative terms in the equations of motion.

For $k\sim T$, the leading spatial dependence of the coupled modes comes from the last term.
Since $\partial_i u_\perp^i=0$, the coupling of $\partial_i\Phi$ to the transverse displacement is a total spatial derivative.
Integrating by parts in both $\hat\tau$ and $\vec{x}$ and including the terms in \eqref{eq:hom_action} which involve $\Phi$ and $\mathbf u_\parallel$, we obtain
\begin{align}\label{eq:soft_action_L_position}
	I_{(2)}[\Phi,\mathbf u_\parallel]=\int_0^{1/T}\!d\hat\tau\int\!d^2x\,
	\left[\frac{\chi_{\varrho\varrho}}{2}\dot\Phi^2
	+\frac{\chi_{\Pi\Pi}}{2}\dot{\mathbf u}_\parallel^2
	-i\varrho_0\dot\Phi\,\partial_i u^i\right].
\end{align}
For our brane $\varrho_0\,ds_0/d\varrho_0=s_0$ and hence the last term reads $(-i\varrho_0\dot\phi+T s_0\dot\epsilon)\partial_i u^i$ in terms of the original phase.

To see how the speed of sound arises from the coupling between the two modes, we complete the square in \eqref{eq:soft_action_L}, obtaining
\begin{align}
	\frac{4T I_{(2)}[\Phi,u_\parallel]}{\mathcal V}
	&=\chi_{\varrho\varrho}\left(\omega_n\Phi_n
	-i\frac{\varrho_0}{\chi_{\varrho\varrho}}k u_{\parallel,n}\right)^2
	+\chi_{\Pi\Pi}\left(\omega_n^2+c_s^2 k^2\right)u_{\parallel,n}^2\,,\nn
	c_s^2&=\frac{\varrho_0^2}{\chi_{\varrho\varrho}\chi_{\Pi\Pi}}
	=\frac{\varrho_0}{\mu\chi_{\varrho\varrho}}=\frac12\,,
	\label{eq:soft_coupled_sound}
\end{align}
where we have used that $\varepsilon+p=\mu\varrho_0$ at extremality.
For nonzero harmonics, integrating out the phase thus generates the spatial gradient term for the longitudinal displacement.
If we integrate out the longitudinal displacement instead, we find
\begin{align*}
	I_{\rm eff}^{(2)}[\Phi]
	=\frac{\chi_{\varrho\varrho}}{2}\int_0^{1/T}\!d\hat\tau\int\!d^2x\,
	\left[\dot\Phi^2+c_s^2\,\partial_i\Phi\,\partial_i\Phi\right]\,.
\end{align*}
Notice that in both cases the term quadratic in the spatial derivatives arises from the mixing of the two modes at order $k$ in \eqref{eq:long_mixing}.
To the order we are considering, the coupled modes thus describe sound propagation without attenuation.

\paragraph{Eigenvalues of the coupled modes.}
To recover the individual eigenvalues we also need to take into account the norm \eqref{eq:soft_coupled_metric}.
In terms of the normalised amplitudes $G_n^{1/2}z$ the matrix of the quadratic form reads
\begin{align}\label{eq:soft_coupled_normal}
	G_n^{1/2}M_n G_n^{-1/2}
	=\frac{1}{2r_0}
	\begin{pmatrix}
		7\omega_n &-i\sqrt{21}k\\
		-i\sqrt{21}k&6\omega_n
	\end{pmatrix}.
\end{align}
Its eigenvalues are precisely those of \eqref{eq:coupled_sol} and coalesce at $k_c=n\pi T/\sqrt{21}$.
The determinant
\begin{align*}
	\det M_n=\frac{\det(G_nM_n)}{\det G_n}
	=\frac{21}{2r_0^2}\left(\omega_n^2+\frac{k^2}{2}\right)
\end{align*}
remains regular at $k_c$.
At fixed $T$, the additional factor of $\omega_n^2$ in $\det(G_nM_n)$ cancels against the corresponding factor in $\det G_n$.
Indeed, the normalisation of the functional measure in \eqref{eq:norm_cond} introduces a factor of $\sqrt{\det G_n}$ in the integration over the amplitudes $z$.
In units in which $\mu_r=1$, the Gaussian integral for a single cosine thus gives
\begin{align*}
	\left(\frac{\det G_n}{\det(G_nM_n)}\right)^{1/2}
	=\frac{1}{\sqrt{\det M_n}}
	=\frac{1}{\sqrt{\lambda_+\lambda_-}}\,.
\end{align*}
Including the identical contribution from the sine, we thus obtain $(\lambda_+\lambda_-)^{-1}$, in agreement with Section~\ref{sec:One_loop_res}.

\paragraph{Relation to the outer profiles.}
Let us finally relate the equations of motion following from \eqref{eq:soft_action_L_position} to the outer solutions of Section~\ref{subsec:zero_out}.
We denote the temperature variation at fixed $\mu$ in the static outer $U(1)$ solution by $\delta T_{\rm out}$.
For the positive frequency component $\Phi^{(+)}=\Phi_n e^{i(\omega_n\hat\tau+kx)}/2$ of the cosine we find
\begin{align}
	\delta T_{\rm out}^{(+)}
	=T\,\frac{14\sqrt{3}n}{LD_n}\,\frac{LD_n}{7}\Phi^{(+)}
	=\frac{\omega_n}{\alpha}\Phi^{(+)}\,,\qquad
	\alpha=\frac{ds_0}{d\varrho_0}=\frac{\pi}{\sqrt{3}}\,.
\end{align}
Here we have restored the overall factor of $T$ and the normalisation of the phase in \eqref{eq:soft_coupled_basis}.
Combining the two harmonics gives $\delta T_{\rm out}=-i\dot\Phi/\alpha$, so that from the equation of state we obtain
\begin{align}
	\delta\varrho
	&=\left.\left(\frac{\partial\varrho}{\partial T}\right)_\mu\right|_{T=0}\delta T_{\rm out}
	=-i\chi_{\varrho\varrho}\dot\Phi\,,\qquad
	\delta p=s_0\,\delta T_{\rm out}=-i\varrho_0\dot\Phi\,.
\end{align}
Similarly, for a displacement along $x$, \eqref{eq:tr_M_2} gives $T v_\tau=-\dot u_\parallel$, so that upon setting $\hat\tau=it$ the fluid velocity is $v=-\partial_t u_\parallel$.
Varying \eqref{eq:soft_action_L_position} with respect to $\Phi$ and $u_\parallel$ and continuing to Lorentzian time, we thus obtain,
\begin{align}
	\partial_t\delta\varrho+\varrho_0\,\partial_x v=0\,,\qquad
	\chi_{\Pi\Pi}\,\partial_t v+\partial_x\delta p=0\,.
\end{align}
These are the linearised charge and momentum conservation equations to ideal order in the sound channel.

\section{Pitfalls near extremality}\label{app:Pit}

Consider a generic soft mode of a near extremal geometry, whose eigenvalue at fixed $n$ and small $T$ at leading order is  $\lambda_{pert}=a \,n\,T$. Suppose also, for concreteness, that $n=1$ is the lower bound for it. In a perturbative near extremal approach, the contribution to $\mathrm{log}(\mathrm{det}\Delta)$, using zeta-regularisation, is
\begin{align}\label{eq:pred_pert}
    \sum_{n=1}^{\infty}\mathrm{log}(\lambda_{pert})=-\frac{1}{2}\mathrm{log}(T)+\mathcal{O}(T^0)\,.
\end{align}

Suppose that at finite $T$ this branch contains one discrete radial eigenmode with eigenvalue $\lambda(n,T)$ for each Matsubara harmonic $1\leq n\leq c/T$, where $c/T$ is taken to be an integer. The contribution of this tower to $\log\det\Delta$ is then,
\begin{align}\label{eq:tot_calc}
  \sum_{n=1}^{\frac{c}{T}}\mathrm{log}(\lambda)=\sum_{n=1}^{\frac{c}{T}}\mathrm{log}(\lambda_{pert})+\sum_{n=1}^{\frac{c}{T}}\mathrm{log}\left(\frac{\lambda}{\lambda_{pert}}\right)\,, 
\end{align}
where the first term can be computed exactly in terms of the gamma function,
\begin{align}
  \sum_{n=1}^{\frac{c}{T}}\mathrm{log}(\lambda_{pert})=\mathrm{log}\left(\Gamma\left(\frac{c}{T}+1\right)\right)+\frac{c}{T}\mathrm{log}(a\, T)\,. 
\end{align} 
Further sending $T\to0$ and using Stirling's approximation, we find
\begin{align}
    \sum_{n=1}^{\frac{c}{T}}\mathrm{log}(\lambda_{pert})=-\frac{1}{2}\mathrm{log}(T)+\frac{1}{T}(c\,\mathrm{\log}(a\, c)-c)+\mathcal{O}(T^0)\,.
\end{align}
Modulo the $\frac{1}{T}$ term, we see that the logarithmic term agrees with \eqref{eq:pred_pert}. Thus, if \eqref{eq:pred_pert} is to capture all the $\mathrm{log}(T)$ dependence of \eqref{eq:tot_calc}, a necessary condition is that the sum 
\begin{align}\label{eq:extra_term}
    \sum_{n=1}^{\frac{c}{T}}\mathrm{log}\left(\frac{\lambda}{\lambda_{pert}}\right)
\end{align}
does not produce further $\mathrm{log}(T)$ terms as $T\to 0$.


At fixed $n$, we know only that $\lambda/\lambda_{\rm pert}=1+\mathcal{O}(T)$. For example, take $\lambda=anT+bn^3T^2$ with $a,b>0$. The relative correction $(b/a)n^2T$ becomes of order one already at $n\sim\sqrt{a/(bT)}$. For $c/T$ an integer, the Euler--Maclaurin formula gives
\begin{align*}
\sum_{n=1}^{c/T}\log\left(1+\frac{b}{a}n^2T\right)&=
\int_0^{c/T}\log\left(1+\frac{b}{a}T x^2 \right)\,dx+\frac{1}{2}\log\left(1+\frac{bc^2}{aT} \right)+\mathcal{O}(1)\nn
&=\frac{c}{T}\left[\log\left(\frac{bc^2}{aT}\right)-2\right]
+\pi\sqrt{\frac{a}{bT}}
+\frac{1}{2}\log\left(\frac{bc^2}{aT}\right)
+\mathcal{O}(1)\,.
\end{align*}
The upper boundary term contributes a further $-\frac{1}{2}\log T$ to \eqref{eq:extra_term}. Thus the coefficient of the standalone $\log T$ term in \eqref{eq:tot_calc} is $-1$, whereas the leading spectrum in \eqref{eq:pred_pert} gives $-\frac{1}{2}$.


For the rotating BTZ black hole, the Schwarzian eigenvalues are known at finite temperature~\cite{Kolanowski:2024zrq,Acito:2025hka}. Let $N=T_R/T$, with the right-moving temperature $T_R$ held fixed. Requiring the fluctuations to preserve the boundary sources restricts the tower to $2\leq |n|\leq N$~\cite{Bac:2026eqj}. On this range the ratio of the exact eigenvalue to its leading term is $1-|n|/(2N)$. Its logarithm is smooth up to the last mode, so the sum over positive $n$ is $N\int_0^1\log(1-x/2)\,dx+\mathcal{O}(1)$. Hence \eqref{eq:extra_term} produces no additional $\log T$. Including both signs of $n$ and the Gaussian factor $-\frac{1}{2}$, the leading eigenvalues reproduce the $+\frac{3}{2}\log T$ term in the exact one-loop $\log Z$~\cite{Kolanowski:2024zrq}.

In the toy example, we sum over discrete modes up to $n=c/T$, where $\lambda_{\rm pert}=ac$ remains finite while $\lambda=ac+bc^3/T$ diverges as $T\to0$. For the Reissner–Nordström black brane, the radial scattering continuum begins at a finite eigenvalue. A discrete branch with this growth must therefore merge into the continuum as $n$ increases, before reaching $n=c/T$ at sufficiently small $T$. The additional $-\frac{1}{2}\log T$ in the example arises from extending the discrete sum past this point. In the RN determinant, the scattering states instead contribute through an integral over the radial spectral density at each Matsubara harmonic.

\acknowledgments

AD and PK are supported by the Leverhulme Research Project Grant RPG-2023-058. AD is supported by STFC grant ST/T000708/1.

\bibliographystyle{JHEP}
\bibliography{refsthesis.bib}

\end{document}